\documentclass[conference]{IEEEtran}
\IEEEoverridecommandlockouts

\usepackage{cite}
\usepackage{amsmath,amssymb,amsfonts}
\usepackage{graphicx}
\usepackage{textcomp}
\usepackage{listings}
\usepackage{xcolor}

\usepackage[font=small,skip=2pt]{caption}
\usepackage[font=small,skip=1pt]{subcaption}
\usepackage{mathtools}
\usepackage{xspace}
\usepackage{tikz}
\usepackage{booktabs}
\usepackage{tabularx}
\usepackage{array}
\usepackage{makecell}
\usepackage[nohyperlinks,printonlyused,nolist]{acronym}%
\usepackage{amsmath}
\usepackage{stmaryrd}
\usetikzlibrary{positioning,arrows.meta,calc,backgrounds,fit,shapes}
\usepackage{amssymb}
\usepackage{pifont}

\usepackage{amsthm}
\usepackage{algorithm}
\usepackage{hyperref}
\usepackage{orcidlink}
\usepackage{algpseudocode}
\tikzset{
  piece/.style={draw, rounded corners, minimum width=1.5cm, minimum height=0.7cm, align=center},
  cedge/.style={-, thick},
  sedge/.style={-, thick, dashed},
  dedge/.style={->, thick, >=Stealth},
  lab/.style={font=\scriptsize\sffamily},
  classbox/.style={rounded corners, draw, thick, inner sep=8pt},
}
\lstdefinestyle{sql}{
  language=SQL,
  basicstyle=\ttfamily\scriptsize,
  keywordstyle=\bfseries,
  showstringspaces=false,
  breaklines=true,
  breakindent=1.5em,
  breakatwhitespace=true,
  columns=fullflexible,
  frame=none,
  aboveskip=0.6em,
  belowskip=0.6em,
  xleftmargin=0.8em,
  morekeywords={NEW,OLD}
}

\providecommand{\figdir}{figures}

\newtheorem{definition}{Definition}
\newtheorem{lemma}{Lemma}
\newtheorem{assumption}{Assumption}
\newtheorem{remark}{Remark}
\newtheorem{theorem}{Theorem}

\newcommand{\conf}{\mathit{conf}}

\newcommand{\finechop}{\textsc{FineChop}\xspace}

\begin{document}

\title{Trigger-Aware-Finechop: Serializable Execution of Chopped Transactions in the Presence of Triggers
\thanks{Funded by the Deutsche Forschungsgemeinschaft (DFG, German Research Foundation) – SFB 1608 – 501798263. This research is edited by our textician, Daniel Shea.}
}

\author{\IEEEauthorblockN{Zenon Zacouris\,\orcidlink{0009-0008-7806-2507}}
\IEEEauthorblockA{\textit{Technical University of Munich}\\
Munich, Germany \\
zenon.zacouris@tum.de}
\\
\IEEEauthorblockN{Ralf Reussner\,\orcidlink{0000-0002-9308-6290}}
\IEEEauthorblockA{\textit{Karlsruhe Institute of Technology}\\
Karlsruhe, Germany \\
reussner@kit.edu}
\and
\IEEEauthorblockN{Benedikt Jutz\,\orcidlink{0009-0006-2110-7159}}
\IEEEauthorblockA{\textit{Karlsruhe Institute of Technology}\\
Karlsruhe, Germany \\
benedikt.jutz@kit.edu}
\\
\IEEEauthorblockN{Maribel Acosta\,\orcidlink{0000-0002-1209-2868}}
\IEEEauthorblockA{\textit{Technical University of Munich}\\
Munich, Germany \\
maribel.acosta@tum.de}
}

\maketitle

\begin{abstract}
Database systems use a variety of triggers to satisfy integrity constraints and keep derived values up to date.
These triggers induce additional work per transaction and so also increase contention in the system.
The natural solution here would be transaction chopping.
However, in the particular case of triggers, chopping may cause non-serializable executions.
The reason is that the algorithms of classic transaction chopping fail to consider the conflicts induced by triggers.
In this paper, we introduce \textsc{Trigger-Aware-Finechop}, an extension of the FineChop algorithm to allow considering the triggers of a transaction.
We show formally in the proofs of the transaction chopping that final choppings produced by \textsc{Trigger-Aware-Finechop} are ensured to be serializable executions.
We provide a complexity analysis of our \textsc{Trigger-Aware-Finechop} algorithm, and we evaluate our approach using the Payment transaction from the TPC-C benchmark.
The results show that for 8 clients per warehouse, the chopped transaction performs 4 times better than the unchopped variant.
Although the improvement is highly dependent on the lock hold time of the data item with the highest contention, we are able to define a deterministic rule for when chopping provides benefits.
\end{abstract}

\begin{IEEEkeywords}
transaction chopping, FineChop, triggers, Event-Condition-Action rules
\end{IEEEkeywords}

\section{Introduction}
Triggers in database systems ensure that the systems remain up to date and also conform to integrity constraints.
Triggers are commonly executed in coupled execution, that is, in the same atomic unit as the transaction.
Furthermore, triggered operations acquire locks, with the consequence that they raise the potential for conflicts in data access by increasing contention.
The outcome is, a transaction requires longer wait times in the execution.
Such wait times can be reduced, for operations anyway, using transaction chopping~\cite{shasha1995transaction}.

Chopping splits a transaction into pieces, because the pieces normally complete faster than a transaction in its entirety.
Chopped pieces are able to release their locks sooner and in this way, increase concurrency in the system.
Yet, triggers have not been considered by classic transaction chopping.
Here arises the challenge of serializable execution in the presence of triggers: \emph{Classic transaction chopping is unable to account for the conflicts induced by a trigger because the transaction does not statically include all operations executing in its atomic unit}.

Consider this example of a trigger and two transactions, $T_1$ and $T_2$:
\begin{itemize}
    \item $T_1$ transfers an amount $x$ from account $a$ to account $b$
    \item These changes to both accounts are reacted to by the trigger, so that $c = a + b$
    \item $T_2$ reads the value of $c$
\end{itemize}

\begin{figure}[t]
\centering
\tikzset{
  piece/.style={draw, rounded corners=2pt, minimum height=4.5mm,
                inner sep=2pt, font=\footnotesize, fill=white},
  cyc/.style={piece, draw=blue!70, fill=blue!8},
  dirty/.style={piece, draw=red!70, fill=red!8},
  safe/.style={piece, draw=green!50!black, fill=green!10},
  cedge/.style={semithick, blue!70},
  order/.style={-latex, densely dashed},
  tlbl/.style={font=\footnotesize},
  clbl/.style={font=\tiny, inner sep=1pt, fill=white, text=blue!70}
}
\newcommand{\dec}{\mathrel{-}=}
\newcommand{\inc}{\mathrel{+}=}
\newcommand{\trig}[1]{{\color{orange!80!black}#1}}
 
\begin{subfigure}[t]{\linewidth}
\centering
\begin{tikzpicture}[x=1mm, y=1mm]
\node[piece, minimum width=19mm] (p1) at (-3,0)  {$a \dec x$};
\node[piece, minimum width=19mm] (p2) at (30,0)  {$b \inc x$};
\node[dirty] (r)  at (13.5,-10) {$r(c)$};
\node[tlbl] at (-21,0)   {$T_1$};
\node[tlbl] at (-21,-10) {$T_2$};
\draw[order] (p1) -- (p2);
\end{tikzpicture}
\caption{Triggers ignored: $T_2$ does not conflict with $T_1$.}
\label{fig:motiv-oblivious}
\end{subfigure}
 
\vspace{2mm}
 
\begin{subfigure}[t]{\linewidth}
\centering
\begin{tikzpicture}[x=1mm, y=1mm]
\node[cyc]  (p1) at (-3,0)  {$a \dec x,\ \trig{c \dec x}$};
\node[cyc]  (p2) at (30,0)  {$b \inc x,\ \trig{c \inc x}$};
\node[safe] (r)  at (13.5,-10) {$r(c)$};
\node[tlbl] at (-21,0)   {$T_1$};
\node[tlbl] at (-21,-10) {$T_2$};
\draw[order] (p1) -- (p2);
\draw[cedge] (p1.south) -- node[clbl, left=0.5mm] {C} (r.north west);
\draw[cedge] (p2.south) -- node[clbl, right=0.5mm] {C} (r.north east);
\end{tikzpicture}
\caption{Triggers considered: $T_2$ conflicts with both steps of $T_1$.}
\label{fig:motiv-aware}
\end{subfigure}
 
\caption{Transfer $T_1$ split into two steps; triggers (orange) maintain $c = a + b$.}
\label{fig:motivation}
\end{figure}
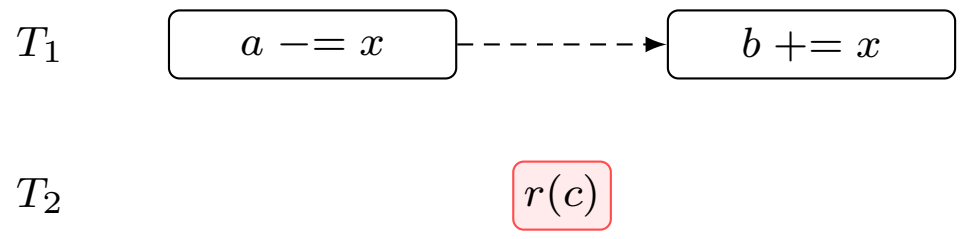

\autoref{fig:motiv-oblivious} shows the conflict graph for $T_1$ and $T_2$ under classic transaction chopping.
Here, the execution may potentially be rendered non-serializable precisely for the reason that classic transaction chopping is oblivious to triggers.
$T_1$ is split into two pieces, and since no piece conflicts with $T_2$, either of the transactions (or alternatively, either of the pieces of $T_1$) may be executed in any order.
However, each of the $T_1$ pieces triggers an additional change to $c$, and this is the value which  $T_2$ will read.
The consequence may be a dirty read, because the read value depends on when $T_2$ executes relative to the two pieces of $T_1$.

By way of contrast, in \autoref{fig:motiv-aware} we see the conflict graph under a transaction chopping that is aware of triggers.
Here $T_2$ conflicts with both parts of $T_1$.
Here the advantage over classic chopping is that the exact circumstances of serializable execution are knowable; namely, serializable execution is ensured only when $T_2$ is run either before or after $T_1$.

As this example illustrates, the purpose of transaction chopping is to construct a chopping graph in which a single transaction is chopped but all other transactions are left unchopped.
The vertices of the chopping graph are the chopped pieces of this single transaction, and the other unchopped transactions.
Between vertices, two types of edges can be exist: S-edges between pieces of the same transaction; C-edges between conflicting vertices.
In transaction chopping theory, if at least one S-edge and at least one C-edge are contained in a cycle, then chopping may cause a non-serializable execution.
It is the risk of such non-serializability that makes classic transaction chopping inadequate to the task when triggers are present.

In this paper, we adapt classic transaction chopping to enable serializable execution, even in the presence of triggers.
Our initial, intentionally naive solution was to extend the operation set of a transaction to include the triggered operations.
The method failed because it happened that the triggered operations were also chopped from their triggering operation, thereby violating the coupled execution semantics.
As a next step, we introduced a merge rule, thus moving consciously beyond classic transaction chopping.
According to our new rule, two pieces are merged if either contains an operation which has triggered some operation in the other piece.
In that way, we come to the approach presented in this study, \textsc{Trigger-Aware-Finechop}\footnote{\url{https://github.com/zenon-z/trigger-aware-transaction-chopping}}.
Our approach extends classic transaction chopping by adapting the conflict definition to account for triggered operations.
We introduce two equivalence relations to facilitate reasoning about connected conflict components (i.e., cliques of C-edges) and also about pieces of a transaction (i.e., cliques of S-edges).
We are able formally to show that our method produces the finest chopping of trigger-aware transactions for serializable execution.

The benefits of our trigger-aware transaction chopping are verified experimentally on our adaptation of the Payment transaction from the TPC-C benchmark.
One operation of the Payment transaction is to ensure that the year-to-date value of a warehouse matches the sum of year-to-date values of the districts of that warehouse.
We removed that operation and in its place implemented a trigger, in these two ways: one, as an incremental update, and two, as a recomputing update.

Our experimental analysis shows that trigger-aware transaction chopping provides the greatest benefits when the lock time of the most contended rows can be reduced by chopping.
Specifically, throughput is highly dependent on the number of operations executing subsequent to the operation on the most contended row of the TPC-C benchmark (i.e., the warehouse row).

We make the following contributions:
\begin{itemize}
    \item A formalism for trigger-coupled transaction chopping  
    \item A formal correctness proof of transaction chopping in the presence of triggers
    \item An implementation of the algorithm using two-phase locking
    \item An empirical evaluation of the chopping performance yielding a deterministic rule for when transaction chopping provides benefits
\end{itemize}

\section{Preliminaries}

\subsection{Transactions}
We use the transactional formalism to reason about updates.
As in Shasha et al.~\cite{shasha1995transaction}, we distinguish between a transaction program, i.e., a characterization of a transaction, and a transaction instance.
A transaction instance~\cite{bernstein1987concurrency} is a unit of execution that accesses shared data items and is modeled as a partial order of operations on these items.

It is assumed that after a successful commit, transactions leave the database in a consistent state.
Consistency is normally defined as the fulfillment of integrity constraints; therefore,
to accommodate automatic reactions to constraint violations, triggers were introduced~\cite{ceri2000practical}.

\subsection{Triggers}
Triggers in databases are governed by ECA (Event, Condition, Action) rules~\cite{DAYAL1988150}. 
A common choice for the execution semantics of ECA rules is coupled/decoupled~\cite{HSU1988171}.
\textit{Coupled} actions belong to the same atomic unit as their trigger. 
\textit{Decoupled} actions are executed as their own atomic units.

In this study, we combine transaction chopping with triggers.
To that end, we focus on rules that have data changes as events and that produce a set of database access operations.
This subset of triggers has a well-defined mapping from an operation to a set of operations.
We refer to this subset as \textit{consistency-preserving triggers}.

\begin{definition}[Consistency-Preserving Trigger]
    A consistency-preserving trigger is a trigger that produces a set of data access operations for a database state in response to a data change, more formally:
    $$\mathrm{trigger}(op_i, \mathcal{D}) \rightarrow \{op_1, ..., op_n\}.$$
\end{definition}

An example scenario where triggers can be used is denormalization.
Denormalization is a process used to speed up access to computed values (e.g., sums and averages) by storing them in the database~\cite{sanders2001denormalization}.
Keeping these denormalized values up to date is referred to as maintenance.

The view maintenance literature reports on two ways to perform maintenance: \textit{incremental maintenance} and \textit{recomputation}~\cite{Labrinidis2018}.
On the one hand, incremental maintenance applies an increment to the current value of a data item. 
For example, when updating the total earnings after a sale, the current value is incremented by the price of the item sold.

Recomputation, on the other hand, overwrites the current value of a data item by recomputing it.
Again, when updating the total earnings after a sale, the sum of all prior sales is computed and used to overwrite the current value.
Such maintenance typically occurs within the triggering transaction, and so the footprint of the transaction is increased.
As a consequence, the transaction requires more locks, and it holds these locks for longer durations, thereby causing more lock contention and worse performance. 
To reduce lock contention, transaction chopping is effective.

\subsection{Transaction Chopping} 

The idea of transaction chopping is to chop transactions into smaller atomic pieces while still preserving serializability~\cite{shasha1995transaction}.

In transaction chopping, a chopping graph is constructed with vertices corresponding to transaction pieces. The pieces use two types of edges: \textit{conflict} edges exist between non-commutative pieces (i.e., from different transactions), and \textit{sibling} edges exist between pieces from the same transaction. 

\begin{definition}[SC-cycle]
\label{def:sc-cycle}
    An SC-cycle is a simple cycle in the chopping graph that contains at least one conflict edge (C-edge) and one sibling edge (S-edge). 
\end{definition}

If the chopping graph contains an SC-cycle (Definition~\ref{def:sc-cycle}), then the chopping is non-serializable.
A chopping graph in which no transaction is chopped is called the conflict graph. 
To construct the conflict graph, a transaction's conflicts must first be determined. 
To that end, we introduce a conflict relation $conf(S, T)$.
\begin{definition}[Conflict]
Two operations $op$ and $op'$ \emph{conflict}, written
$\conf(op, op')$, if they do not commute. Two operation sets $S$ and
$T$ conflict if some of their operations do:
\[
\conf(S, T) \iff \exists\, op \in S,\, op' \in T:\ \conf(op, op').
\]
\end{definition}

The conflict graph comprises the transactions as vertices, with an edge between two transactions if any of their operations conflict.

\begin{definition}[Conflict Graph]
The conflict graph
$t_1, \ldots, t_n$ is $CG = (V, E)$ with
\begin{align*}
V &= \{t_1, \ldots, t_n\}, \\
E &= \{\, (p, q) \mid 
             \conf(p, q)  \,\}.
\end{align*}
\end{definition}

To perform the transaction chopping~\cite{shasha1995transaction}, private choppings are used. A \emph{private chopping} of a transaction \(T_i\), denoted by \(private(T_i)\), is a partition \(\{p_1,\ldots,p_k\}\) satisfying two properties. First, the partition is rollback-safe, meaning all writes that either precede or execute concurrently with a rollback must be executed within the first piece. Second, no SC-cycle is introduced when \(T_i\) is replaced by its pieces while leaving all other transactions unchanged. Formally, the chopping graph 
\[ \{T_1,\ldots,T_{i-1},p_1,\ldots,p_k,T_{i+1},\ldots,T_n\} \] 
contains no SC-cycle. Thus, only \(T_i\) is partitioned, whereas all other transactions remain atomic. However, in this case, only the inter-transaction dependencies are considered.

To handle the intra-transaction dependencies, a per-transaction dependency graph is built, where the vertices are the pieces of a transaction and the edges represent conflict-ordering constraints between pieces, or more formally, $(p, q) \iff p~\prec~q \, \land conf(p, q)$. If there is any dependency cycle, the pieces in this cycle must be merged into a so-called superpiece.
\begin{definition}[Dependency Graph]
Let $\mathrm{private}(t_i)$ be a private chopping of $t_i=(\mathrm{op}_i,\prec_i)$.
The dependency graph of $t_i$ is $DG(t_i)=(V,E)$, where
$V = \mathrm{private}(t_i)$ and
\[
\begin{aligned}
E=\{(p,p') \mid{}& p\neq p' \land \exists\,op\in p,\ op'\in p' :\\
                 & op\prec_i op' \land \conf(op,op')\}.
\end{aligned}
\]
\end{definition}

The final chopping comprises the private choppings of all transactions which result neither in SC-cycles nor in cycles in the dependency graph. 

\section{Running Example}
\newcommand{\primarykey}[1]{\textit{#1}}
\newcommand{\relationNameDefDistance}{1.5em}
\newcommand{\primarykeyAttr}{blue!25}
\newcommand{\attr}{yellow!50!orange}

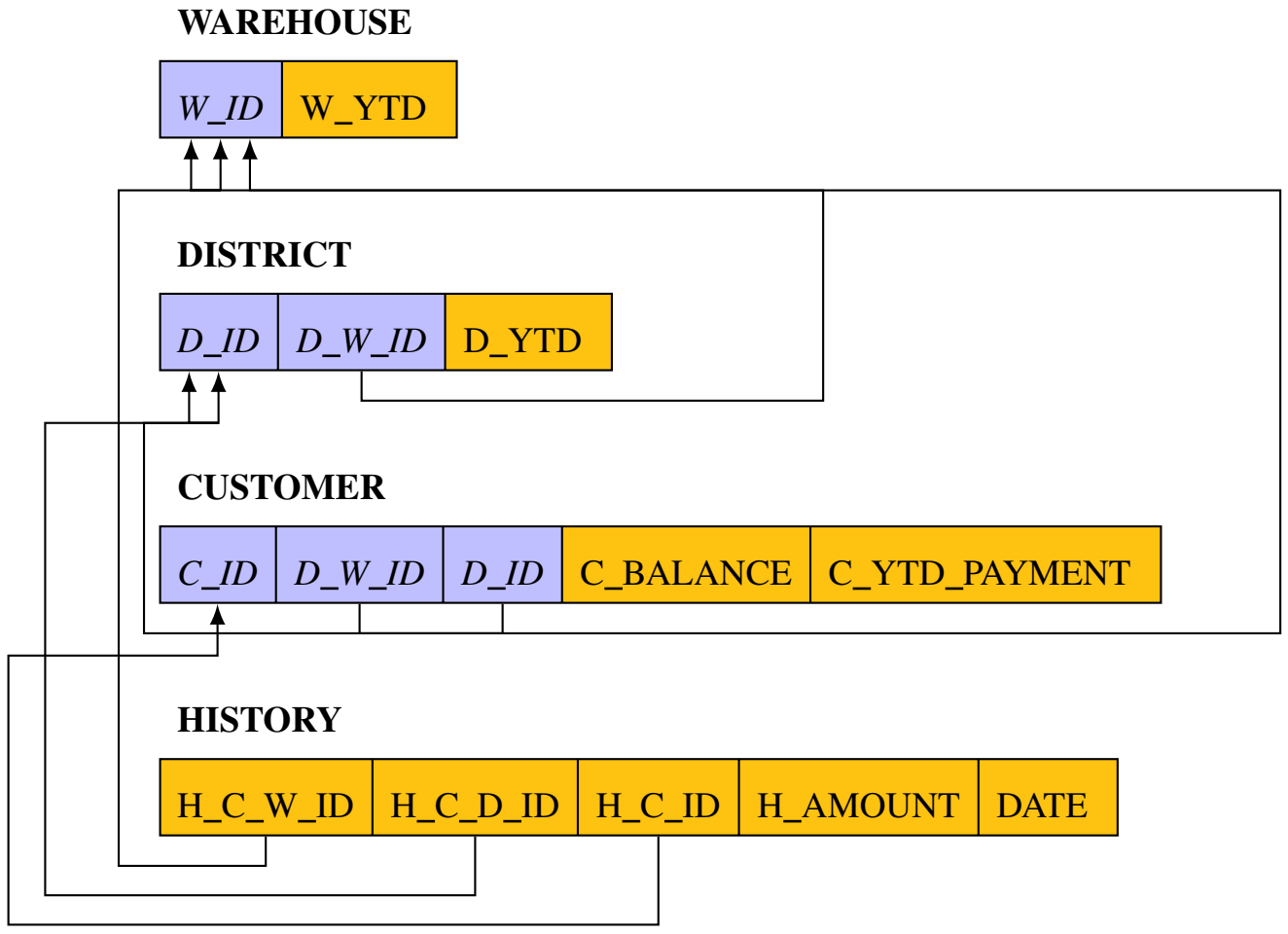
\begin{figure}[t]
    \centering
    \begin{tikzpicture}[
        every node/.style={
            font=\scriptsize
        },
        relation/.style={
            rectangle split,
            rectangle split horizontal, 
            rectangle split parts=#1,
            rectangle split part align=base,
            draw,
            align=center,
            text height=0.8em,
            text centered
        }
    ]
    \node (warehouseName) {\textbf{WAREHOUSE}};
    \node[
        relation=2, anchor = north west, below = \relationNameDefDistance of warehouseName.west, anchor = west,
        rectangle split part fill = {\primarykeyAttr, \attr}
    ] (warehouseDef) {
        \primarykey{W\_ID}
        \nodepart{two} W\_YTD
    };

    \node[below = 3em of warehouseDef.west, anchor = west] (districtName) {\textbf{DISTRICT}};
    \node[
        relation=3, below = \relationNameDefDistance of districtName.west, anchor = west,
        rectangle split part fill = {\primarykeyAttr, \primarykeyAttr, \attr}
    ] (districtDef) {
        \primarykey{D\_ID}
        \nodepart{two} \primarykey{D\_W\_ID}
        \nodepart{three} D\_YTD
    };

    \draw[-latex] (districtDef.two south) 
        -- ++(0,-0.2)
        -| ($(districtDef.three south) + (2, 0)$)
        |- ($(warehouseDef.south) + (0, -1em)$)
        -| (warehouseDef.one south);

    \node[below = 3em of districtDef.west, anchor = west] (customerName)  {\textbf{CUSTOMER}};
    \node[
        relation=5, anchor = north west, below = \relationNameDefDistance of customerName.west, anchor = west,
        rectangle split part fill = {\primarykeyAttr, \primarykeyAttr, \primarykeyAttr, \attr, \attr}
    ] (customerDef) {
        \primarykey{C\_ID}
        \nodepart{two} \primarykey{D\_W\_ID}
        \nodepart{three} \primarykey{D\_ID}
        \nodepart{four} C\_BALANCE
        \nodepart{five} C\_YTD\_PAYMENT
    };
    
    \draw[-latex] (customerDef.two south) 
    -- ++(0,-0.2)
    -| ($(customerDef.five south) + (2, 0)$)
    |- ($(warehouseDef.south) + (0, -1em)$)
    -| ($(warehouseDef.one south) + (0.2, 0)$);
    
    \draw[-latex] (customerDef.three south) 
    -- ++(0,-0.2)
    -| ($(customerDef.one south) + (-0.5, 0)$)
    |- ($(districtDef.one south) + (0, -1em)$)
    -| (districtDef.one south);

    \node[below = 3em of customerDef.west, anchor = west] (historyName)  {\textbf{HISTORY}};
    \node[
        relation=5, anchor = north west, below = \relationNameDefDistance of historyName.west, anchor = west,
        rectangle split part fill = {\attr, \attr, \attr, \attr, \attr}
    ] (historyDef) {
        H\_C\_W\_ID
        \nodepart{two} H\_C\_D\_ID
        \nodepart{three} H\_C\_ID
        \nodepart{four} H\_AMOUNT
        \nodepart{five} DATE
    };

    \draw[-latex] (historyDef.one south) 
    -- ++(0,-0.2)
    -| ($(historyDef.one south) + (-1, 0)$)
    |- ($(warehouseDef.one south) + (0, -1em)$)
    -| ($(warehouseDef.one south) + (-0.2, 0)$);

    \draw[-latex] (historyDef.two south) 
    -- ++(0,-0.4)
    -| ($(historyDef.one south) + (-1.5, 0)$)
    |- ($(districtDef.one south) + (0, -1em)$)
    -| ($(districtDef.one south) + (-0.2, 0)$);

    \draw[-latex] (historyDef.three south) 
    -- ++(0,-0.6)
    -| ($(historyDef.one south) + (-1.75, 0)$)
    |- ($(customerDef.one south) + (0, -1em)$)
    -| (customerDef.one south);
    
    \end{tikzpicture}
    
    \caption{Excerpt of the TPC-C database schema required by the Payment transaction~\cite[Clause 1]{tpc_2010}.
    Primary key attributes are in cells with a \textcolor{\primarykeyAttr}{light blue} background, other attributes are in cells with an \textcolor{\attr}{orange} background.
    Arrows denote foreign key relationships.
    }
    \label{fig:paymentDBSchema}
\end{figure}
\begin{figure*}
\centering
\tikzset{
  piece/.style={draw, rounded corners=2pt, minimum width=6mm,
                minimum height=4.5mm, inner sep=1.5pt, font=\footnotesize},
  conf/.style={piece, draw=red!70, fill=red!8},
  wide/.style={piece, font=\scriptsize},
  wideconf/.style={wide, draw=red!70, fill=red!8},
  whole/.style={draw, rounded corners=2pt, minimum height=4.5mm,
                inner sep=2pt, font=\scriptsize, draw=red!70, fill=red!8},
  cedge/.style={semithick, red!70},
  sedge/.style={densely dashed},
  redge/.style={densely dotted, semithick},
  lbl/.style={font=\tiny, inner sep=1pt, fill=white, fill opacity=1,
              text opacity=1},
  clbl/.style={lbl, text=red!70},
  tlbl/.style={font=\footnotesize}
}

\begin{subfigure}[t]{0.48\textwidth}
\centering
\begin{tikzpicture}[x=1mm, y=1mm]
\foreach \n/\x/\t in {a1/0/{$o_1$}, a3/11/{$o_3$}, a4/22/{$o_4$}, ac/33/{$c_4$},
                      a6/55/{$o_6$}}
  \node[piece] (\n) at (\x,0) {\t};
\foreach \n/\x/\t in {a5/44/{$o_5$}, a7/66/{$o_7$}}
  \node[conf] (\n) at (\x,0) {\t};
\node[whole, minimum width=72mm] (B) at (33,-9)
  {$o_1,o_3,o_4,c_4,o_5,o_6,o_7$};
\node[tlbl] at (-7,0) {$T_1$};
\node[tlbl] at (-7,-9) {$T_2$};
\foreach \u/\v in {a1/a3, a3/a4, a4/ac, ac/a5, a5/a6, a6/a7}
  \draw[sedge] (\u) -- node[lbl, above] {S} (\v);
\draw[redge] (a4) to[bend left=55] node[lbl, above] {trigger} (ac);
\draw[cedge] (a5.south) -- node[clbl, pos=0.5, left=0.3mm] {C} (a5.south |- B.north);
\draw[cedge] (a7.south) -- node[clbl, pos=0.5, right=0.3mm] {C} (a7.south |- B.north);
\end{tikzpicture}
\caption{Incremental: one SC-cycle, $o_5$--$o_7$}
\label{fig:chop-inc-pre}
\end{subfigure}
\hfill
\begin{subfigure}[t]{0.48\textwidth}
\centering
\begin{tikzpicture}[x=1mm, y=1mm]
\foreach \n/\x/\t in {c1/0/{$o_1$}, c3/11/{$o_3$}, c4o/22/{$o_4$},
                      c4c/33/{$c_4$}, c6/60/{$o_6$}}
  \node[wide] (\n) at (\x,0) {\t};
\node[wideconf] (c57) at (47,0) {$o_5,o_7$};
\node[whole, minimum width=66mm] (D) at (30,-9)
  {$o_1,o_3,o_4,c_4,o_5,o_6,o_7$};
\node[tlbl] at (-7,0) {$T_1$};
\node[tlbl] at (-7,-9) {$T_2$};
\foreach \u/\v in {c1/c3, c3/c4o, c4o/c4c, c4c/c57, c57/c6}
  \draw[sedge] (\u) -- node[lbl, above] {S} (\v);
\draw[redge] (c4o) to[bend left=55] node[lbl, above] {trigger} (c4c);
\draw[cedge] (c57.south) -- node[clbl, pos=0.5, right=0.3mm] {C} (c57.south |- D.north);
\end{tikzpicture}
\caption{Finest chop of $T_1$: six pieces}
\label{fig:chop-inc-post}
\end{subfigure}

\vspace{3ex}

\begin{subfigure}[t]{0.48\textwidth}
\centering
\begin{tikzpicture}[x=1mm, y=1mm]
\foreach \n/\x/\t in {e1/0/{$o_1$}, e3/11/{$o_3$}, e6/55/{$o_6$}}
  \node[piece] (\n) at (\x,0) {\t};
\foreach \n/\x/\t in {e4/22/{$o_4$}, ec/33/{$c_4$}, e5/44/{$o_5$}, e7/66/{$o_7$}}
  \node[conf] (\n) at (\x,0) {\t};
\node[whole, minimum width=72mm] (F) at (33,-9)
  {$o_1,o_3,o_4,c_4,o_5,o_6,o_7$};
\node[tlbl] at (-7,0) {$T_1$};
\node[tlbl] at (-7,-9) {$T_2$};
\foreach \u/\v in {e1/e3, e3/e4, e4/ec, ec/e5, e5/e6, e6/e7}
  \draw[sedge] (\u) -- node[lbl, above] {S} (\v);
\draw[redge] (e4) to[bend left=55] node[lbl, above] {trigger} (ec);
\foreach \n/\s in {e4/left, ec/left, e5/right, e7/right}
  \draw[cedge] (\n.south) -- node[clbl, pos=0.5, \s=0.3mm] {C} (\n.south |- F.north);
\end{tikzpicture}
\caption{Recomputing: cycle of $o_4$, $c_4$, $o_5$, $o_7$}
\label{fig:chop-rec-pre}
\end{subfigure}
\hfill
\begin{subfigure}[t]{0.48\textwidth}
\centering
\begin{tikzpicture}[x=1mm, y=1mm]
\foreach \n/\x/\t in {g1/0/{$o_1$}, g3/11/{$o_3$}, g6/52/{$o_6$}}
  \node[wide] (\n) at (\x,0) {\t};
\node[wideconf] (gm) at (31,0) {$o_4,c_4,o_5,o_7$};
\node[whole, minimum width=64mm] (H) at (28,-9)
  {$o_1,o_3,o_4,c_4,o_5,o_6,o_7$};
\node[tlbl] at (-7,0) {$T_1$};
\node[tlbl] at (-7,-9) {$T_2$};
\foreach \u/\v in {g1/g3, g3/gm, gm/g6}
  \draw[sedge] (\u) -- node[lbl, above] {S} (\v);
\draw[cedge] (gm.south) -- node[clbl, pos=0.5, right=0.3mm] {C} (gm.south |- H.north);
\end{tikzpicture}
\caption{Finest chop of $T_1$: four pieces}
\label{fig:chop-rec-post}
\end{subfigure}

\caption{Private chopping of Payment under the two trigger variants}
\label{fig:chop-payment}
\end{figure*}
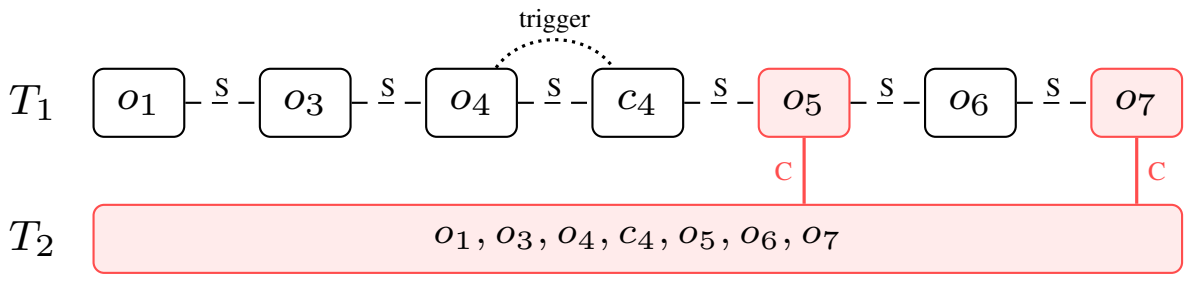
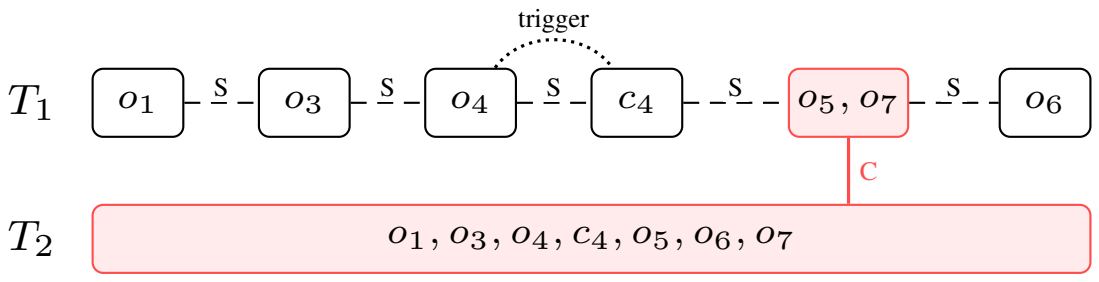
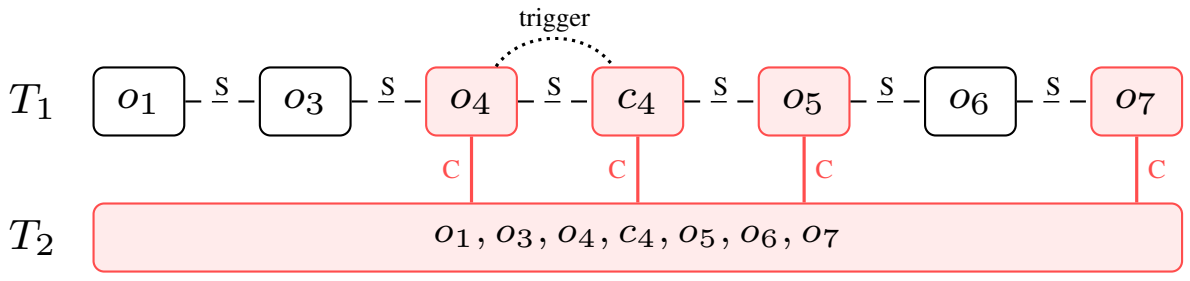
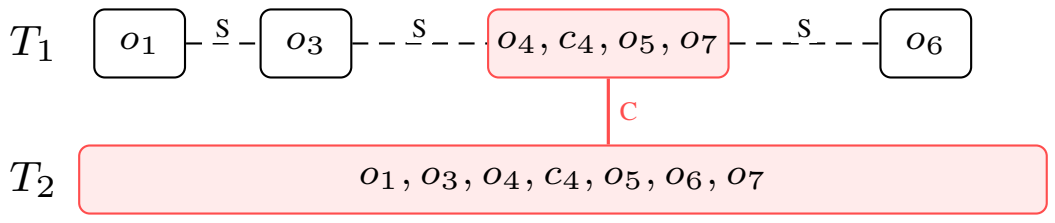
Here we use the payment transaction from the TPC-C benchmark~\cite{tpc_2010} in order to provide motivation for trigger-aware transaction chopping as well as to highlight the challenges of transaction chopping in the presence of triggers.

\subsection{Payment Transaction}
The Payment business transaction updates a customer's balance and reflects the payment on the district and
warehouse sales statistics.
In TPC-C, each database represents one company, and each company has one or more warehouses, each of which is represented by a row in the warehouse table.
A warehouse has 10 districts (i.e., 10 rows in the district table), and a district has 3,000 customers (i.e., 30,000 rows in the customer table per warehouse).
Each payment is recorded in a history.
\autoref{fig:paymentDBSchema} shows the data schema describing only the columns relevant for our work.

The Payment transaction consists of the following seven operations:
\begin{enumerate}
    \item[op 1] select WAREHOUSE row,
    \item[op 2] increases W\_YTD of its warehouse by H\_AMOUNT,
    \item[op 3] select DISTRICT row
    \item[op 4] increases D\_YTD of its district by H\_AMOUNT
    \item[op 5] decreases the customer's C\_BALANCE by H\_AMOUNT, increases the customer's C\_YTD\_PAYMENT, 
    \item[op 6] increments the customer's C\_PAYMENT\_CNT,
    \item[op 7] inserts a history row recording the payment
\end{enumerate}

Between the tables WAREHOUSE and DISTRICT, TPC-C defines the consistency condition \texttt{W\_YTD = sum(D\_YTD)}, which is maintained by \texttt{op 2}. 

\subsection{Original Payment Transaction Adapted by Replacing One Operation with One Trigger}

Now \texttt{op 2} of the original Payment transaction is replaced by our trigger and so is no longer part of the set of Payment operations.
We perform transaction chopping on this adapted payment transaction to see the effects of this change. 
This trigger fires whenever \texttt{D\_YTD} changes and writes its triggered change to the corresponding warehouse row, i.e., after \texttt{op 4}.
We restore consistency in two ways: through incremental maintenance and through recomputing maintenance.

\paragraph{Incremental maintenance} Incremental triggers require minimal computational overhead because they only increment the warehouse's W\_YTD with the
same value as the district's D\_YTD. 
Hence, incremental triggers require only a single lock on W\_YTD. 
Since we do not have access to the updated value H\_AMOUNT, we compute this directly:
 
\begin{lstlisting}[style=sql]
-- trigger (incremental)
UPDATE warehouse
   SET W_YTD = W_YTD + (NEW.D_YTD - OLD.D_YTD)
 WHERE W_ID = NEW.D_W_ID;
\end{lstlisting}

\paragraph{Recomputing maintenance} Triggering a recomputation of the sum by adding all D\_YTD values of the districts belonging to a warehouse produces a different workload but yields the same result.
Until the piece commits, a lock is required both on all district rows included in the summation and on the corresponding warehouse row.
This is done as follows:
 
\begin{lstlisting}[style=sql]
-- trigger (recomputing)
UPDATE warehouse
   SET W_YTD = (SELECT sum(s.D_YTD)
                  FROM (SELECT D_YTD FROM district
                         WHERE D_W_ID = NEW.D_W_ID
                           FOR SHARE) s)
 WHERE W_ID = NEW.D_W_ID;
\end{lstlisting}

\subsection{Chopping Algorithm of Original Payment Transaction Fails because of Adaptation by Trigger}

\finechop~\cite{shasha1995transaction} is a transaction-chopping algorithm for arbitrary transaction sets, but it is unaware of triggers.
\finechop splits a transaction into single operations, merges the operations in the same conflict component into a single piece, and then merges pieces that lie on a cycle in the intra-transaction dependency graph.

Triggers add operations to a transaction, thereby increasing its potential conflicts and SC-cycles.
Since the triggers of a database schema are statically known, a natural approach is to add the transitive closure of each transaction’s triggers to it and then apply \finechop.

Triggers may be executed either in the same atomic unit as their trigger (known as coupled) or in their own atomic unit (known as decoupled).
For this reason, we split our analysis of chopping in the presence of triggers into two parts: (1) coupled trigger execution and (2) decoupled trigger execution.

\autoref{fig:chop-inc-pre} shows the conflict graph for two Payment transactions with the incremental trigger $c_4$, which is triggered by the increment of D\_YTD in $o_4$.
$T_1$ is split into individual operations and $T_2$ remains whole.
Since $o_5$ and $o_7$ lie on an SC-cycle, they are merged, which yields a finest chopping of six pieces (\autoref{fig:chop-inc-post}).
Under \textit{coupled} trigger execution, $c_4$ must run in the same atomic unit as $o_4$, so this chopping violates the coupled semantics.
Since any coarsening of a correct chopping is correct~\cite{shasha1995transaction}, merging the pieces of $o_4$ and $c_4$ fixes this.
Under \textit{decoupled} trigger execution, $c_4$ runs in its own atomic unit, so the chopping is already correct.

\autoref{fig:chop-rec-pre} shows the conflict graph for two Payment transactions with the recomputing trigger $c_4$.
$c_4$ adds itself and $o_4$ to the SC-cycle, so the finest chopping merges $o_4$, $c_4$, $o_5$, and $o_7$ into one piece and consists of four pieces (\autoref{fig:chop-rec-post}).
Under \textit{coupled} trigger execution, $o_4$ and $c_4$ must share a piece, so this chopping is correct.
Under \textit{decoupled} trigger execution, $c_4$ must run in its own piece, but splitting it from $o_4$, $o_5$, and $o_7$ breaks the chopping; hence, no chopping satisfies both the chopping rules and decoupled execution.

Our running example shows that chopping with coupled triggers is always satisfiable, whereas chopping with decoupled triggers sometimes is not.
Decoupled triggers require splitting, and splitting the finest chopping yields an incorrect chopping.
Coupled triggers require merging, and any merge of a correct chopping remains correct.
We therefore focus on coupled triggers.

\section{Transaction Chopping with Coupled Triggers}
We prevent triggers from being incorrectly split from their triggering operation by adapting the definition of $private(t_i)$; now, the definition also states that all triggers must be atomic with their triggering operation. 
In this way, we introduce a second merge rule: Two pieces must be merged if one contains an operation $op$ and the other contains an operation $op_1$ triggered by $op$.

To represent the set of trigger rules, we use the set $\mathrm{triggers}$. 
This set contains pairs $(\mathrm{op}_1,\mathrm{op_t})$, where $\mathrm{op}_1$ is the operation that triggers and $\mathrm{op_t}$ is the resulting set of triggered operations.

We compute the transitive closure of triggers so as to enable reasoning about those precise operations which are transitively triggered by any given operation.
Our rationale is the following: We check conflicts on the level of individual operation, and so we must also identify the operations triggered on that same level.
Hence, given any one operation, we aim to know, at once, all the operations triggered by it.

\begin{definition}[Transitive Closure of Triggers]
Let $\mathrm{triggers}\subseteq O \times \mathcal{P}(O)$ be the set of all consistency-preserving triggers. 
We derive the binary relation $R_{trigger} = \{(op, op') \, | \, op' \in trigger(op)\}$, where $R_{trigger} \subseteq O \times O$.
We write $\mathrm{R_{triggers}}^+$ for its transitive closure.

\end{definition}

The transitive closure of triggers allows us to define the trigger projection of an operation, which is, the set of triggers that an operation can trigger, plus itself.

\begin{definition}[Trigger Projection]
The trigger projection of an operation $op$ is $op$ together with all operations transitively triggered by $op$:
\[
  \pi(op) = \{op\} \cup \{op' \mid (op, op') \in \mathrm{R_{triggers}}^+\}.
\]
Given a transaction $t_i = (\mathrm{op}_i, \prec_i)$, the trigger projection
of $t_i$ is the union of the trigger projections of all its operations:
\[
  \pi(t_i) = \bigcup_{op \in \mathrm{op}_i} \pi(op).
\]
\end{definition}

Now, to perform transaction chopping with triggers, we compute the trigger closure for each transaction. 
We extend the operation set of a transaction by the trigger projection of each operation in that set, while crucially as well, respecting the triggering order. We formalize this as follows:

\begin{definition}[Trigger Closure of a Transaction]\label{def:tx-cpr-closure}
The trigger closure $t_i^*$ of transaction $t_i = (\mathrm{op}_i, \prec_i)$
is $t_i^* = (\mathrm{op}_i^*, \prec_i^*)$, where
\begin{align*}
  \mathrm{op}_i^* &= \pi(t_i),\\
  \prec_i^*       &= \prec_i \cup \bigl(\mathrm{R_{triggers}}^+ \cap (\mathrm{op}_i^* \times \mathrm{op}_i^*)\bigr).
\end{align*}

\end{definition}

No original operation of $\mathrm{op}_i$ is itself triggered, so the triggered operations do not introduce cycles into $\prec_i^*$; therefore, $t_i^*$ is a well-formed partial order.

To ensure that the operations in a trigger projection are ultimately contained in a single piece, we introduce the atomic trigger relation. 

\begin{definition}[Atomic Trigger Relation]
Let \(t_i=(\mathrm{op}_i,\prec_i)\). The relation \(\equiv_R\) on
\(\mathrm{op}_i^*\) groups every triggering operation together with
the operations in its trigger projection:
\[
op_1 \equiv_R op_2
\iff
\exists\, op \in \mathrm{op}_i :\;
op_1, op_2 \in \pi(op).
\]
\end{definition}

\begin{assumption}[Freshness of triggered operations]\label{ass:freshness}
Every triggered operation is a unique instance: for all $(op_1, op'), (op_2, op') \in \mathrm{triggers}$, we have $op_1 = op_2$, and no triggered operation coincides with an original operation of any transaction.
\end{assumption}

\begin{remark}[Disjoint projection partitions]\label{rem:partition}
On account of Assumption~\ref{ass:freshness}, the projections of distinct original operations are pairwise disjoint, and every operation of $\mathrm{op}_i^*$ lies in the projection of exactly one $op \in \mathrm{op}_i$.
Hence $\{\pi(op) \mid op \in \mathrm{op}_i\}$ partitions $\mathrm{op}_i^*$.
\end{remark}

\begin{figure}[t]
\centering
\begin{tikzpicture}[
  piece/.style={draw, rounded corners=2pt, minimum width=6mm,
                minimum height=4.5mm, inner sep=1.5pt, font=\footnotesize,
                fill=white},
  sedge/.style={densely dashed},
  redge/.style={densely dotted, semithick},
  lbl/.style={font=\tiny, inner sep=1pt, fill=white},
  classbox/.style={rounded corners=3pt, inner sep=1.5pt},
  single/.style={classbox, draw=gray!60, fill=gray!10,
                 label={[font=\tiny\sffamily, text=gray]below:singleton}},
  x=1mm, y=1mm]

\foreach \n/\x/\t in {a1/0/{$o_1$}, a3/11/{$o_3$}, a4/22/{$o_4$},
                      ac/33/{$c_4$}, a5/44/{$o_5$}, a6/55/{$o_6$},
                      a7/66/{$o_7$}}
  \node[piece] (\n) at (\x,0) {\t};
\node[font=\footnotesize] at (-8,0) {$T_1$};

\foreach \u/\v in {a1/a3, a3/a4, a5/a6, a6/a7, ac/a5}
  \draw[sedge] (\u) -- node[lbl, above] {S} (\v);
\draw[sedge] (a4) -- node[lbl, above, fill=green!8] {S} (ac);

\draw[redge] (a4) to[bend left=55] node[lbl, above, fill=green!8] (rl) {R} (ac);

\begin{pgfonlayer}{background}
  \foreach \n in {a1, a3, a5, a6, a7}
    \node[single, fit=(\n)] {};
  \node[classbox, draw=green!50!black, fill=green!8, fit=(a4)(ac)(rl),
        label={[font=\tiny\sffamily, text=green!50!black]below:$\equiv_R$ class}] {};
\end{pgfonlayer}
\end{tikzpicture}
\caption{The atomic CPR relation \(\equiv_R\) for the payment transaction.}
\label{fig:equivR}
\end{figure}
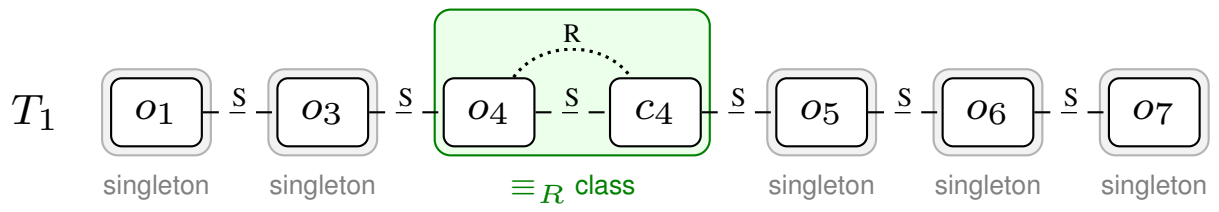

$\equiv_R$ is the equivalence relation whose classes are exactly the projections of $\pi(op)$; in other words, if two operations appear in the same trigger projection, then they are in the same R-equivalence class, as well.
\autoref{fig:equivR} illustrates the atomic trigger relation.
Since $o_4\xrightarrow{\mathrm{trigger}}c_4,$ the trigger projection of \(o_4\) is $\pi(o_4)=\{o_4,\,c_4\}.$
Hence, $o_4\equiv_R c_4,$ whereas \(o_1, o_3, o_5, o_6,\) and $o_7$ each form singleton \(\equiv_R\)-classes.

The original \finechop algorithm assigns operations to pieces based solely on their conflict classes. 
However, this is insufficient for triggers because the coupled-execution semantics will be violated if operations belonging to the same trigger projection are contained in different pieces.
To prevent such violations, we enforce the atomicity of every trigger projection and to this end, introduce the atomicity constraint.

\begin{definition}[Atomicity Constraint]
\label{def:atomicity}
Let \(t_i=(\mathrm{op}_i,\prec_i)\), be a transaction,
and $t_i^{*} = (\mathrm{op}_i^*, \prec_i^*)$ its trigger closure. 
Let $p$ and $p'$ be pieces of $t_i^{*}$, and let \(op_1\in p\) and
\(op_2\in p'\) and $p \neq p'$. 
\[
op_1\equiv_R op_2 \implies p \text{ and } p' \text { must be merged.}
\]

\end{definition}

Our atomicity constraint merges all pieces containing operations which appear in the same trigger projection.
Without this constraint in place, there may be operations $op_1$ and $op_2$, such that \(op_1\equiv_R op_2\) that are assigned to different pieces $op_1 \in p$, $op_2 \in p'$ and \(p\neq p'\); in other words, a single trigger projection may split across multiple pieces.

Our method produces correct choppings, but in the process, we introduce a merge rule which is not required by the original transaction chopping but is required by us, to allow accounting for triggered operations.

\section{Trigger-Aware Transaction Chopping}
The previous section assumed that the trigger closure of every transaction is materialized. 
However, this introduced a new atomicity-merging rule into the \finechop algorithm to simulate the coupled-execution semantics of triggers.
This raises the question: can we include triggers only through their conflict information?
To answer this question, we introduce trigger-aware transaction chopping, \textsc{Trigger-Aware-FineChop},  which takes the original set of transactions and the set of triggers. 
Since the coupling mode is an execution semantics, the triggered operations automatically execute in the same atomic unit as the triggering operation; therefore, we would no longer require the atomicity constraint. 
We show that \textsc{Trigger-Aware-FineChop} is the original \finechop~\cite{shasha1995transaction} algorithm, with only the conflict relation changed, and show that the classical lemmas still hold under the adapted relation.
Furthermore, we show that changing the conflict relation to consider the trigger projection of an operation, rather than the operation itself, yields the same finest chopping as transaction chopping with coupled triggers (\textsc{Trigger-Atomic-FineChop}).

\begin{theorem}[Equivalence]\label{thm:equiv}
For every transaction set $T=\{t_1,\dots,t_n\}$ and trigger relation
$\mathrm{triggers}$,
\begin{gather*}
\textsc{Trigger-Aware-FineChop}(T,\mathrm{triggers})\\
=\\
\textsc{Trigger-Atomic-FineChop}(T^*,\mathrm{triggers}),
\end{gather*}
where $T^*=\{t_1^*,\dots,t_n^*\}$ is the set of trigger closures.
\end{theorem}
Transaction chopping consists of three stages: (i)~construct the conflict graph, (ii)~compute the private choppings, and (iii)~check the dependency graph for cycles. 
The output is a function of these three structures, so Theorem~\ref{thm:equiv} follows once each stage is shown to produce equivalent results (Sections \ref{sec:choppingWithTriggers:conflictGraphs}, \ref{sec:choppingWithTriggers:privateChoppings}, and \ref{sec:choppingWithTriggers:dependencyGraphs}). 
Throughout, we identify vertices via $t_i \mapsto t_i^*$.
\begin{figure}[t]
\centering
\tikzset{
  piece/.style={draw, rounded corners=2pt, minimum width=6mm,
                minimum height=4.5mm, inner sep=1.5pt, font=\footnotesize,
                fill=white},
  conf/.style={piece, draw=red!70, fill=red!8},
  whole/.style={draw, rounded corners=2pt, minimum height=4.5mm,
                inner sep=2pt, font=\scriptsize, fill=white},
  wholeconf/.style={whole, draw=red!70, fill=red!8},
  cedge/.style={semithick, red!70},
  sedge/.style={densely dashed, black!50},
  redge/.style={densely dotted, semithick},
  faded/.style={opacity=0.2},
  lbl/.style={font=\tiny, inner sep=1pt},
  clbl/.style={lbl, text=red!70},
  tlbl/.style={font=\footnotesize},
  classbox/.style={rounded corners=3pt, inner sep=1.5pt},
  single/.style={classbox, draw=gray!50, fill=gray!50},
}

\begin{subfigure}[t]{\linewidth}
\centering
\begin{tikzpicture}[x=1mm, y=1mm]
\foreach \n/\x/\t in {a1/0/{$o_1$}, a3/11/{$o_3$}, a4/22/{$o_4$},
                      ac/33/{$c_4$}, a6/55/{$o_6$}}
  \node[piece] (\n) at (\x,0) {\t};
\foreach \n/\x/\t in {a5/44/{$o_5$}, a7/66/{$o_7$}}
  \node[conf] (\n) at (\x,0) {\t};
\node[wholeconf, minimum width=72mm] (B) at (33,-9)
  {$o_1,o_3,o_4,c_4,o_5,o_6,o_7$};
\node[tlbl] at (-7,0) {$T_1$};
\node[tlbl] at (-7,-9) {$T_2$};

\foreach \u/\v in {a1/a3, a3/a4, a4/ac, ac/a5, a5/a6, a6/a7}
  \draw[sedge] (\u) -- node[lbl, above] {S} (\v);
\draw[redge] (a4) to[bend left=55] node[above, lbl] {R} (ac);
\draw[cedge] (a5.south) -- node[clbl, left=0.3mm] {C} (a5.south |- B.north);
\draw[cedge] (a7.south) -- node[clbl, right=0.3mm] {C} (a7.south |- B.north);

\begin{pgfonlayer}{background}
  \foreach \n in {a1, a3, a4, ac, a6}
    \node[single, fit=(\n)] {};
\end{pgfonlayer}
\end{tikzpicture}
\caption{One $\equiv_C$ class: $o_5$, $o_7$ and $T_2$ (red); all other pieces are singletons.}
\label{fig:equiv-c}
\end{subfigure}

\vspace{2mm}

\begin{subfigure}[t]{\linewidth}
\centering
\begin{tikzpicture}[x=1mm, y=1mm]
\foreach \n/\x/\t in {b1/0/{$o_1$}, b3/11/{$o_3$}, b4/22/{$o_4$},
                      bc/33/{$c_4$}, b5/44/{$o_5$}, b6/55/{$o_6$},
                      b7/66/{$o_7$}}
  \node[piece] (\n) at (\x,0) {\t};
\node[whole, minimum width=72mm] (B2) at (33,-9)
  {$o_1,o_3,o_4,c_4,o_5,o_6,o_7$};
\node[tlbl] at (-7,0) {$T_1$};
\node[tlbl] at (-7,-9) {$T_2$};

\foreach \u/\v in {b1/b3, b3/b4, b4/bc, bc/b5, b5/b6, b6/b7}
  \draw[sedge] (\u) -- node[lbl, above] {S} (\v);
\draw[redge, faded] (b4) to[bend left=55] (bc);
\draw[cedge, faded] (b5.south) -- (b5.south |- B2.north);
\draw[cedge, faded] (b7.south) -- (b7.south |- B2.north);

\begin{pgfonlayer}{background}
  \node[classbox, draw=blue!60, fill=blue!8, fit=(b1)(b7)] {};
  \node[single, fit=(B2)] {};
\end{pgfonlayer}
\end{tikzpicture}
\caption{$\equiv_S$ classes: all pieces of $T_1$ (blue); $T_2$ is a singleton.}
\label{fig:equiv-s}
\end{subfigure}

\caption{Conflict (top) and sibling (bottom) equivalence classes for the
chopped Payment transaction.}
\label{fig:equivalence-classes}
\end{figure}
\subsection{Conflict Graph Equivalence}
\label{sec:choppingWithTriggers:conflictGraphs}
Transaction pieces are merged when they are in the same conflict component.
Therefore, we require the equivalence of conflict graphs to ensure equivalence between the \textsc{Trigger-Aware-FineChop} and \textsc{Trigger-Atomic-FineChop}.
\begin{lemma}[Conflict graph equality]\label{lem:cg}
$CG(T,\mathrm{triggers}) = CG^*(T^*)$.
\end{lemma}

\begin{proof}
By Definition~\ref{def:tx-cpr-closure},
$\mathrm{op}_i^*=\pi(t_i)$, hence
\[
\conf(\mathrm{op}_i^*,\mathrm{op}_j^*)
\iff
\conf\bigl(\pi(t_i),\pi(t_j)\bigr),
\]
so the edge conditions of the two graphs coincide; the vertex sets are identified by $t_i\mapsto t_i^*$, i.e., there is a mapping $\pi$ where $\forall i: \pi(t_i) = t_i^*$. 
\end{proof}

\begin{remark}[Completeness of projection conflicts]\label{rem:four-cases}
Writing $\pi(t_i)=\mathrm{op}_i\cup trigger_i$ and using the
distributivity of $\conf$ over unions,
\begin{align*}
\conf\bigl(\pi(t_i),\pi(t_j)\bigr) \iff{}
  & \conf(\mathrm{op}_i,\mathrm{op}_j)\\
  &{}\lor \conf(\mathrm{op}_i,\mathrm{trigger}_j)\\
  &{}\lor \conf(\mathrm{trigger}_i,\mathrm{op}_j)\\
  &{}\lor \conf(\mathrm{trigger}_i,\mathrm{trigger}_j).
\end{align*}
\end{remark}

Projection conflicts thus capture exactly the conflicts among original operations, between either transaction and the triggers triggered by the other, and among the triggered triggers.

\subsection{Private Chopping Equivalence}
\label{sec:choppingWithTriggers:privateChoppings}
The private chopping determines how a transaction is split into pieces after accounting for inter-transaction conflicts. 
Equality between the two private choppings, therefore, would show that \textsc{Trigger-Aware-FineChop} and \textsc{Trigger-Atomic-FineChop} produce the same pieces.
\begin{lemma}[Private chopping equality]\label{lem:pc}
For every $t_i$, the private chopping of $t_i$ for the \textsc{Trigger-Aware-FineChop} case equals the private chopping of $t_i^*$ under \textsc{Trigger-Atomic-FineChop}.
\end{lemma}

Recall that private chopping is the finest chop among all transactions, that is rollback-safe and therefore avoids SC-cycles.
To reason about the equivalence between the two private choppings, we first need to identify such SC-cycles.

\begin{definition}[Conflict Relation]
Let \(G\) denote the chopping graph. Two pieces \(p\) and \(q\) are \emph{conflict-equivalent}, written \(p\equiv_C q\), if there exists a path between them consisting only of \(C\)-edges.
\end{definition}

The conflict relation partitions the pieces into connected components of the conflict graph. Each conflict class then contains all the pieces that conflict with each other.

\begin{definition}[Sibling Relation]
Let \(G\) denote the chopping graph. Two pieces \(p\) and \(q\) are \emph{sibling-equivalent}, written \(p~\equiv_S~q\), if they belong to the same transaction.
\end{definition}

The sibling relation partitions the pieces according to their originating transaction. 
Figure~\ref{fig:equivalence-classes} illustrates the resulting conflict and sibling equivalence classes.

Together, the sibling and conflict relations provide a suitable characterization of SC-cycles:

\begin{lemma}
\label{lm:scCyclesDef}
An SC-cycle exists if and only if there exist two distinct pieces \(p\) and \(q\) such that
\[
p\neq q,\qquad
p\equiv_C q,\qquad
p\equiv_S q.
\]
\end{lemma}

\begin{proof}
Suppose \(p\neq q\), \(p\equiv_C q\), and \(p\equiv_S q\). 
Since \(p\equiv_C q\), there exists a path
\[
p
\xleftrightarrow{C}
p_1
\xleftrightarrow{C}
\cdots
\xleftrightarrow{C}
q.
\]
Furthermore, \(p\equiv_S q\) implies that \(p\) and \(q\) are connected by an \(S\)-edge. 
Hence, the conflict path, together with the sibling edge, forms an SC-cycle.

Conversely, every SC-cycle contains an \(S\)-edge connecting two pieces of the same transaction. 
Removing this \(S\)-edge leaves a path consisting solely of \(C\)-edges between the same two pieces. 
Therefore, \(p\equiv_C q\) and \(p\equiv_S q\), completing the proof.
\end{proof}

\begin{lemma}
Let \(P\) be a valid chopping. Then every conflict equivalence class
contains at most one piece of any transaction.
\end{lemma}

\begin{proof}
Suppose, for contradiction, that there exist two different transaction pieces $p$ and $q$ from the same transaction $T$ that are in the same conflict equivalence class, i.e.
\[
p \not= q,
\quad
p\equiv_C q
\qquad\text{and}\qquad
p\equiv_S q.
\]
By Lemma~\ref{lm:scCyclesDef}, $p$ and $q$ are then in an SC-cycle, which must not occur in a valid chopping.

\end{proof}

The previous lemma implies that, for a correct chopping, each conflict equivalence class can contain at most one piece from a transaction.
In other words, the conflict class determines which pieces must be merged.

\begin{figure}[t]
\centering
\tikzset{
  piece/.style={draw, rounded corners=2pt, minimum width=6mm,
                minimum height=4.5mm, inner sep=1.5pt, font=\footnotesize,
                fill=white},
  conf/.style={piece, draw=red!70, fill=red!8},
  wholeconf/.style={draw, rounded corners=2pt, minimum height=4.5mm,
                    inner sep=2pt, font=\scriptsize, draw=red!70, fill=red!8},
  cedge/.style={semithick, red!70},
  sedge/.style={densely dashed},
  lbl/.style={font=\tiny, inner sep=1pt},
  clbl/.style={lbl, text=red!70},
  tlbl/.style={font=\footnotesize},
  classbox/.style={rounded corners=3pt, inner sep=2pt},
}

\begin{tikzpicture}[x=1mm, y=1mm]
  \node[conf]  (b5) at (0,0)  {$o_5$};
  \node[piece] (b6) at (22,0) {$o_6$};
  \node[conf]  (b7) at (44,0) {$o_7$};
  \node[wholeconf, minimum width=50mm] (B2) at (22,-9)
    {$o_1,o_3,o_4,c_4,o_5,o_6,o_7$};
  \node[tlbl] at (-9,0)  {$T_1$};
  \node[tlbl] at (-9,-9) {$T_2$};
  \draw[sedge] (b5) -- node[lbl, above] {S} (b6);
  \draw[sedge] (b6) -- node[lbl, above] {S} (b7);
  \draw[cedge] (b5.south) -- node[clbl, left=0.3mm]  {C} (b5.south |- B2.north);
  \draw[cedge] (b7.south) -- node[clbl, right=0.3mm] {C} (b7.south |- B2.north);
  \begin{pgfonlayer}{background}
    \node[classbox, draw=red!60, fill=red!4, fit=(b5)(b7)(B2),
          label={[font=\scriptsize\sffamily, text=red!60]above:SC-cycle!}] {};
  \end{pgfonlayer}
\end{tikzpicture}

\caption{Two sibling pieces cannot belong to the same conflict equivalence class.}
\label{fig:conflict-class}
\end{figure}
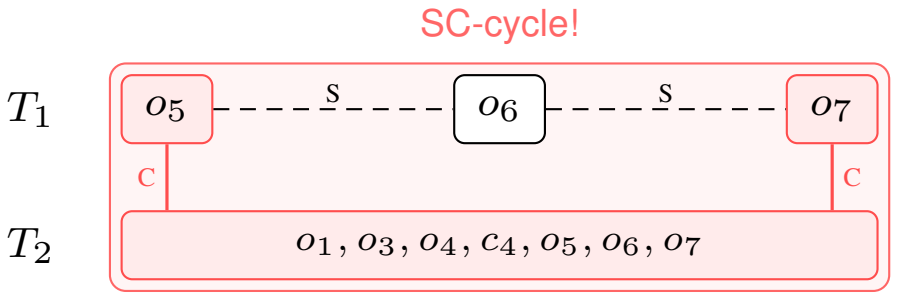

Figure~\ref{fig:conflict-class} shows this concept; a conflict path between two sibling pieces forms an SC-cycle.

To determine equivalence between two private choppings, we show that their merge classes are equivalent.
These merge classes determine when two pieces have to be merged.
\textsc{Trigger-aware-FineChop} merges two pieces if they are in the same conflict class.
Its merge relation $\equiv_M^{\mathrm{aware}}$ is defined as follows:

\begin{definition}[Trigger-Aware Merge Relation]
The relation $\equiv_M^{\mathrm{aware}}$ is defined by
\[
op_1 \equiv_M^{\mathrm{aware}} op_2 
\;\iff\;
\pi(op_1) \equiv_C \pi(op_2).
\]
\end{definition}

In contrast, \textsc{Trigger-atomic-FineChop} has an additional merge rule induced by the atomicity constraint. 
Therefore, the merge relation $\equiv_M^{\mathrm{atomic}}$ is extended to relate two operations if they are either in conflict or in the same trigger projection.

\begin{definition}[Atomic Merge Relation]
The \emph{atomic conflict relation} \(\equiv_M^{\mathrm{atomic}}\) is the smallest equivalence relation on $\mathrm{op}_i^*$ that contains both the conflict relation and the atomicity constraint (Definition~\ref{def:atomicity}), i.e., such that
\[
\{op_1\} \equiv_C \{op_2\} \;\lor\; op_1 \equiv_R op_2
\;\Longrightarrow\;
op_1 \equiv_M^{\mathrm{atomic}} op_2 .
\]
\end{definition}

Private chopping chops a transaction into individual operations and then merges them until all constraints are met; therefore, it suffices to show that the two merge relations are equivalent.

\begin{lemma}[Merge relation equivalence]\label{thm:conf-equiv}
Let $t_i = (\mathrm{op}_i, \prec_i)$ be a transaction and $t_i^* = (\mathrm{op}_i^*, \prec_i^*)$ its trigger closure. 
Then all original operations $op_1, op_2 \in \mathrm{op}_i$ end up in the same merge classes in $\equiv_M^{\mathrm{atomic}}$ as in $\equiv_M^{\mathrm{aware}}$.
\[
op_1 \equiv_M^{\mathrm{aware}} op_2
\iff
op_1 \equiv_M^{\mathrm{atomic}} op_2 .
\]
\end{lemma}

The $\equiv_R$-classes of the trigger-closed transaction are exactly the trigger projections of the original operations.
Therefore, for $op \in \mathrm{op}_i^*$, we write $[op]_R = \{\, op' \in \mathrm{op}_i^* \mid op \equiv_R op' \,\}$ to denote its $\equiv_R$-equivalence class.

\begin{proof}
By definition, $\equiv_M^{\mathrm{aware}}$ and $\equiv_M^{\mathrm{atomic}}$ are the connected-component relations of the respective chopping graphs, restricted to $\mathrm{op}_i$: for $\equiv_M^{\mathrm{atomic}}$, taking the smallest equivalence relation containing $\equiv_C$ and $\equiv_R$ amounts to checking the connected components in the chopping graph after adding the $\equiv_R$-edges. 
We define $G_{\mathrm{atomic}} = (V,E)$ as the atomic chopping graph for trigger-closed transaction $t_i^*$, more formally:
\[
G_{\mathrm{atomic}} = \bigl(\{\{op\} \mid op \in \mathrm{op}_i^*\}
  \cup \{t_j^* \mid j \neq i\},\; E_C \cup E_R\bigr),
\]
The vertices of $G_{\mathrm{atomic}}$ are the pieces containing individual operations $\mathrm{op}_i^*$ of the chopped trigger-closed transaction, and the remaining trigger-closed transactions in full.
From $\equiv_C$, we construct the set of edges $E_C = \{(p, q) | \conf(p, q)\}$, and from $\equiv_R$, we construct the set $E_R = \{(p, q) | p \equiv_R q\}$.

Next, we define $G_{\mathrm{aware}} = (V, E)$ as the trigger-aware chopping graph for transaction $t_i$, more formally: 
\[
G_{\mathrm{aware}} = \bigl(\{\{op\} \mid op \in \mathrm{op}_i\}
  \cup \{t_j \mid j \neq i\},\; E_A\bigr),
\]
The vertices of $G_{\mathrm{aware}}$ are the pieces containing individual operations $\mathrm{op}$ of the chopped original transaction, and the remaining original transactions in full.
From the trigger projections of the transaction pieces, and their conflicts, we construct the edge set $E_A = \{(p, q) | \conf(\pi(p), \pi(q))\}$.

We prove the following statement: for all $op_1, op_2 \in \mathrm{op}_i$, the vertices $\{op_1\}$ and $\{op_2\}$ lie in the same connected component of $G_{\mathrm{atomic}}$ iff $\{op_1\}$ and $\{op_2\}$ lie in the same connected component of $G_{\mathrm{aware}}$. 
In other words, $G_{\mathrm{atomic}}$ and $G_{\mathrm{aware}}$ produce the same partitions of the original operations.

We contract every $\equiv_R$-class in $G_{\mathrm{atomic}}$ to a single vertex; since $\equiv_R$ is an equivalence relation, each R-class induces a clique under $E_R$, and hence is connected; contracting these R-classes preserves the existing connected components.
We call the resulting graph after contraction $G_{\mathrm{atomic}}/{\equiv_R}$.
\autoref{tikz:g-atomic-a} shows the connected conflict component with the red C-edges, and the $\equiv_R$-class with the dotted R-edge. 
\autoref{tikz:g-atomic-b} shows the contracted graph.

Contracting each R-class into a single vertex maintains the existing connected conflict components.
Because $\equiv_R$ is only defined on $t_i^*$, the vertices for the unchopped transactions $t_j^*$ remain unaffected.
Since all $E_R$-edges are intra-class (R-class), by contracting each R-class into a single vertex, the quotient $G_{\mathrm{atomic}}/{\equiv_R}$ retains only conflict edges.

\begin{figure}[t]
\centering
\tikzset{
  vtx/.style={draw, rounded corners=2pt, minimum width=5mm,
              minimum height=4mm, inner sep=1.5pt, font=\scriptsize,
              fill=white},
  vtxw/.style={vtx, minimum width=11mm},
  txv/.style={vtx, fill=gray!12},
  cedge/.style={semithick, red!70},
  redge/.style={densely dotted, semithick},
  lbl/.style={font=\tiny, inner sep=1pt},
  clbl/.style={lbl, text=red!70}
}

\begin{subfigure}[b]{0.31\columnwidth}
\centering
\begin{tikzpicture}[x=1mm, y=1mm]
  \node[vtx] (o1) at (0,0)   {$o_1$};
  \node[vtx] (c1) at (0,-6)  {$c_1$};
  \node[vtx] (o2) at (0,-12) {$o_2$};
  \node[vtx] (o3) at (0,-18) {$o_3$};
  \node[txv] (tj) at (17,-9) {$t_j^*$};
  \draw[redge] (o1) -- node[lbl, left] {R} (c1);
  \draw[cedge] (c1) -- node[clbl, above, pos=0.45] {C} (tj);
  \draw[cedge] (o2) -- node[clbl, below, pos=0.45] {C} (tj);
\end{tikzpicture}
\caption{$G_{\mathrm{atomic}}$}
\label{tikz:g-atomic-a}
\end{subfigure}\hfill
\begin{subfigure}[b]{0.31\columnwidth}
\centering
\begin{tikzpicture}[x=1mm, y=1mm]
  \node[vtxw] (r1) at (0,0)   {$o_1,c_1$};
  \node[vtx]  (o2) at (0,-6)  {$o_2$};
  \node[vtx]  (o3) at (0,-12) {$o_3$};
  \node[txv]  (tj) at (17,-3) {$t_j^*$};
  \draw[cedge] (r1) -- node[clbl, above, pos=0.45] {C} (tj);
  \draw[cedge] (o2) -- node[clbl, below, pos=0.45] {C} (tj);
\end{tikzpicture}
\caption{$G_{\mathrm{atomic}}/{\equiv_R}$}
\label{tikz:g-atomic-b}
\end{subfigure}\hfill
\begin{subfigure}[b]{0.31\columnwidth}
\centering
\begin{tikzpicture}[x=1mm, y=1mm]
  \node[vtxw] (p1) at (0,0)   {$o_1$};
  \node[vtx]  (o2) at (0,-6)  {$o_2$};
  \node[vtx]  (o3) at (0,-12) {$o_3$};
  \node[txv]  (tj) at (17,-3) {$t_j$};
  \draw[cedge] (p1) -- node[clbl, above, pos=0.45] {C} (tj);
  \draw[cedge] (o2) -- node[clbl, below, pos=0.45] {C} (tj);
\end{tikzpicture}
\caption{$G_{\mathrm{aware}}$}
\label{tikz:g-aware-c}
\end{subfigure}

\caption{$G_{\mathrm{atomic}}/{\equiv_R} \cong G_{\mathrm{aware}}$ for the
trigger $o_1 \to c_1$.}
\label{fig:quotient-example}
\end{figure}

The resulting graph $G_{\mathrm{atomic}}/{\equiv_R}$ is isomorphic to $G_{\mathrm{aware}}$.
For this, we construct the isomorphism mapping $\varphi$, which maps between single operations from $t_i$ and their trigger projection (\textbf{M1}), and between the other transactions and their respective trigger projections (\textbf{M2}):

\begin{enumerate}
    \item[\textbf{M1}] $\varphi(op) = \pi(op)$  for $op \in \mathrm{op}_i$, and
    \item[\textbf{M2}] $\varphi(t_j) = \pi(t_j) = t_j^*$ for $j \neq i$. 
\end{enumerate}

By Remark~\ref{rem:partition}, we have that $\pi(op) = [op]_R$, so \textbf{M1} forms a bijection from the original operations $\mathrm{op}_i$ onto $\mathrm{op}_i^*/{\equiv_R}$.
By Definition~\ref{def:tx-cpr-closure}, $\mathrm{op}_j^* = \pi(t_j)$, so \textbf{M2} is a bijection from $t_j$ to $t_j^*$. 
Therefore, $\varphi$ is a bijective mapping from every vertex in $G_{\mathrm{aware}}$ to every vertex in $G_{\mathrm{atomic}}/{\equiv_R}$.

The edge sets in both graphs are defined by the $\conf$ relation on their operations.
For $G_{\mathrm{aware}}$, the conflict relation is defined as the conflict over trigger projections, i.e., $u$ and $v$ conflict $\iff \conf(\pi(u), \pi(v)) \iff $ $\varphi(u)$ and $\varphi(v)$ conflict $\iff \conf(\varphi(u), \varphi(v))$. 
Since $\varphi(v) = \pi(v)$, $\varphi$ is a graph isomorphism, i.e., $G_{\mathrm{aware}} \cong G_{\mathrm{atomic}}/{\equiv_R}$.

\end{proof}

\subsection{Dependency Graph Equivalence}
\label{sec:choppingWithTriggers:dependencyGraphs}
\begin{lemma}[Dependency graph equality]\label{lem:dg}
$DG(T,\mathrm{triggers}) = DG^*(T^*)$.
\end{lemma}

\begin{proof}
By Lemma~\ref{lem:pc}, there is a bijection

\[
\varphi:\equiv_M^{\mathrm{aware}}
\to \, \equiv_M^{\mathrm{atomic}}/{\equiv_R}
\]

mapping each piece to the piece containing its trigger projections.

Since $\prec_i^*\setminus\prec_i$ contains only orderings within a single trigger projection, and every trigger projection is contained in one piece, the ordering between distinct corresponding pieces is preserved.
Moreover, by conflict equivalence,
\[
\conf\bigl(\pi(op),\pi(op')\bigr)
\iff
\conf\bigl(\varphi(op),\varphi(op')\bigr).
\]
Hence, for all distinct pieces $p,p'$,
\[
(p,p')\in E
\iff
(\varphi(p),\varphi(p'))\in E^*.
\]
Thus $\varphi$ is a graph isomorphism, and therefore
\[
DG(T,\mathrm{triggers})\cong DG^*(T^*).
\]
\end{proof}

\begin{proof}[Proof of Theorem~\ref{thm:equiv}]
Immediate from Lemmas~\ref{lem:cg}, \ref{lem:pc}, and \ref{lem:dg}, since the chopping produced by either algorithm is determined by its conflict graph, private choppings, and dependency graph.
\end{proof}

\section{Algorithm}

\subsection{Algorithm Description}
We modify the \finechop algorithm of Shasha et al. \cite{shasha1995transaction} to account for the presence of triggers.
As formally shown in \autoref{thm:equiv}, transaction chopping with triggers amounts to adapting the conflict relation such that, for each operation, its triggered operations are considered.
Algorithm~\ref{alg:triggerAwareFineChop} shows its pseudocode.

\begin{algorithm}
\caption{Trigger-Aware FineChop for a transaction $T$ in the transaction set $\mathcal{T}$ given $\mathrm{triggers}$}
\label{alg:triggerAwareFineChop}
\small
\begin{algorithmic}[1]
\Statex \textbf{Construct Initial Chopping}
\If{there are rollback statements in $T$}
    \State $p_1 \gets$ all writes of $T$ that may precede or run concurrently with a rollback statement
\Else
    \State $p_1 \gets \{$first primitive access of $T\}$
\EndIf
\State $P \gets \{p_1\} \cup \{\{x\} : x$ a primitive access of $T$, $x \notin p_1\}$

\Statex \textbf{Build Trigger-Aware Conflict Graph}
\State $\mathcal{T}' \gets \mathcal{T} \setminus \{T\}$ 
\State Construct $G=(V,E_C)$ with $V = P \cup \mathcal{T}'$ and
\begin{align*}
  E_C = \{(u,v) \mid{} & \mathit{conf}(\pi(u),\pi(v))\}
\end{align*}

\State Compute the connected components of $G$ induced by $E_C$
\Statex \textbf{Merge Pieces}
\ForAll{connected components $K$ of $G$}
    \State $K_T \gets K \cap P$
    \If{$|K_T| > 1$, say $K_T = \{p_{e_1},\ldots,p_{e_k}\}$ with
    $e_1 < \cdots < e_k$}
        \State $p_{e_1} \gets p_{e_1} \cup p_{e_2} \cup \cdots \cup p_{e_k}$
        \State $P \gets P \setminus \{p_{e_2},\ldots,p_{e_k}\}$
    \EndIf
\EndFor
\State \Return $P$
\end{algorithmic}
\end{algorithm}

The initialization step (Lines 1 - 6) is the same as in the standard \finechop algorithm.
We construct an initial chopping whose parts $p \in P$ are all composed of the primitive operations of the transaction $T$.
To ensure the chopping's rollback safety, any rollback statements are placed in the first piece $p_1$ of the chopping (Lines 1 - 3).

As in standard \finechop, the initial pieces are merged together (Lines 7 - 17).
We construct the conflict graph $G$ over the pieces $P$ and the remaining transactions $\mathcal{T}'$.
We then determine its connected components $K$ (Lines 8 - 10).
Each component is merged into $P$: 
If we take the intersection $K_T$ of $K$ and $P$, we retain the piece $p_{e_1}$ in $P$, remove all other pieces $p_{e_k}$, and combine them with $p_{e_1}$ instead (Lines 10 - 17).

The main difference is in the construction of $G$ (Line 8).
In standard \finechop, conflicts between transaction pieces are only identify between their original operations.
For Trigger-Aware \finechop, we need to also identify conflicts between the trigger projections $\pi(p)$.

\subsection{Complexity Analysis}
In the following complexity analysis, we use $n$ to refer to the number of transactions, $m$ as the maximum number of operations in a transaction, and $c$ as the maximum projection size of an operation, i.e., $c = max_{op}|\pi(op)|$. We view $\mathrm{triggers}$ as a directed graph $G_{trigger} = (V_{trigger}, E_{trigger})$, where 
$E_{trigger} = R_{trigger}$ and
$V_{trigger} = \{op \,|\, \exists op_1: (op, op_1) \in E_{trigger} \lor (op_1, op) \in E_{trigger}\}$. Next, $e^\pi$ is the number of projected C-edges.
\paragraph{Transitive trigger closure}
To compute the transitive trigger closure for each operation, we can either compute the full closure over $G_{trigger}$ or compute the reachability per operation that occurs in a transaction. Computing the reachability for a single operation over $G_{trigger}$ would cost $O(V_{trigger} + E_{trigger})$. The full closure would then cost $O(V_{trigger} * (V_{trigger} + E_{trigger}))$. Doing the same per transaction would require at most $n*m$ computations in the worst case; however, since duplicate operations across transactions are possible, we use memoization to avoid recomputing the same reachabilities. This reduces the cost to $S$ computations, where $S \leq n*m$ is the number of distinct operations across all transactions. For $n*m < V$, we have $S < V$, and, therefore $O(S*(V_{trigger} + E_{trigger})) \leq O(V*(V_{trigger} + E_{trigger}))$. For $n*m > V$, we have the worst case of $S = V$, since computing the projection of transactions without triggers is free, and we can have at most $V$ distinct operations that are triggered, so the general case reduces to $S \leq V$. Since $S \leq n*m \land S \leq V$, we get $S \leq min(n*m, V)$, which gives us: $O(S*(V_{trigger} + E_{trigger})), S \leq min(n*m, V)$.
\paragraph{Conflict Detection} 
Detecting conflicts takes time proportional to the time required to sort all variables, according to Shasha et al.~\cite{shasha1995transaction}. 
To implement a similar method, we deconstructed each piece into a pair (data item, payload) and then sorted them by data item. 
The payload includes information such as the operation applied to the data item and the piece to which this operation belongs.
After sorting, all conflicting pieces are adjacent.
The complexity of this is $O(N * log N)$ for the sorting, where N is the number of distinct (data item, payload) pairs. 
These pairs are constructed from the individual operations in the pieces.
Since we assume complete splitting of each piece into individual operations, for $n$ transactions of size $m$, each with $c$ triggers, we get $N = n*m*c$.
The final complexity of conflict detection is then $O(nmc * log \,\, nmc)$.
\paragraph{Merging Pieces}
To know which pieces to merge, we compute the connected conflict components. 
For each transaction, we construct a chopping graph by splitting it into pieces containing only primitive operations, while keeping the other $n - 1$ transactions unchopped.
This gives us $m$ pieces for this transaction in the chopping graph, and a single piece of the others. 
In total, that gives us the vertex count $|V| = m + n - 1$.
The number of C-edges of the projected conflict graph is $e^\pi$. 
To calculate the connected components in this graph would cost $O(|V| + e^\pi) = O(m + n + e^\pi)$ per transaction.
For all $n$ transactions, the cost of this step is $O(n * (m + n + e^\pi))$.

\section{Evaluation}
To confirm the practical benefits of applying transaction chopping in the presence of triggers, we answer four questions: 
\begin{enumerate}
    \item How does transaction chopping affect performance in the presence of triggers?
    \item What are the scenarios in which transaction chopping with triggers is beneficial?
    \item How does transaction chopping with triggers affect the time decomposition of a transaction?
    \item What is the performance impact of merging the finest chop into coarser pieces?
\end{enumerate}
\subsection{Experimental Setup}
All experiments were done on a 64-bit Linux server with an AMD EPYC 9224 24-core CPU (48 threads), 566\,GiB RAM, and 7\,TB SSD storage.
The experiments were conducted by adapting the TPC-C Payment workload to include triggers.

The experiments ran in PostgreSQL 16.15, with the Postgres instance on 15 cores and the clients on a separate 8-core cluster on the same machine.
As the entire database was run in memory, commits were faster.
Each transaction runs under strict two-phase locking on rows, and all transactions acquire their locks in the order warehouse, district, and customer to avoid deadlocks. 
Each configuration starts with a fresh database instance, discarding the warm-up run, and is run 10 times. 
The means are reported with 95\% confidence intervals.

\subsection{Contention}
\label{sec:contention}

\begin{figure}[t]
  \centering
  \includegraphics[width=\columnwidth]{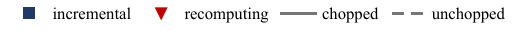}\\[2pt]
  \begin{subfigure}[t]{0.48\columnwidth}
    \includegraphics[width=\linewidth]{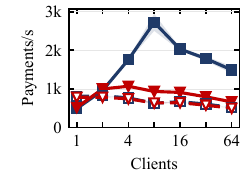}
    \caption{1 warehouse}
    \label{fig:gain-clients}
  \end{subfigure}
  \hfill
  \begin{subfigure}[t]{0.48\columnwidth}
    \includegraphics[width=\linewidth]{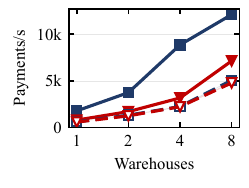}
    \caption{32 clients}
    \label{fig:gain-warehouses}
  \end{subfigure}
  \caption{Throughput of the four arms.}
  \label{fig:throughput}
\end{figure}

\begin{figure}[t]
  \centering
  \begin{subfigure}[t]{0.48\columnwidth}
    \includegraphics[width=\linewidth]{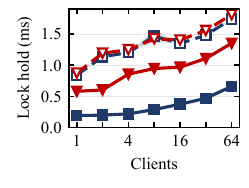}
    \caption{1 warehouse}
    \label{fig:hold-wh1}
  \end{subfigure}
  \hfill
  \begin{subfigure}[t]{0.48\columnwidth}
    \includegraphics[width=\linewidth]{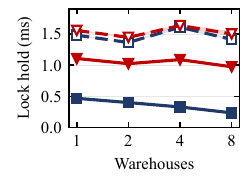}
    \caption{32 clients}
    \label{fig:hold-c32}
  \end{subfigure}
  \caption{Time the warehouse lock is held per Payment (median).}
  \label{fig:hold}
\end{figure}

When transactions try to read or write to the same resource, this is referred to as contention.
Since contention significantly affects database performance, we investigate how different contention levels affect transaction chopping with triggers. We study increased contention in two ways: (1) we maintain a single warehouse and increase the number of concurrent clients attempting to access this warehouse. A single warehouse means that we have a single warehouse row in the warehouse table, through which updates must be serialized, and (2) we keep the concurrent client count at 32 and vary the number of warehouses from 1 to 8. Increasing the number of warehouses reduces contention by affecting the main bottleneck: the warehouse table, which has one row per warehouse.

\autoref{fig:gain-clients} shows that increasing the number of clients increases the throughput for the chopped executions of the payment transaction. 
The payment transaction with the incremental trigger increases its throughput three-fold by 8 clients.
From 16 clients upwards, throughput declines as additional clients are added.
This can be attributed to the fact that there is just a single warehouse row that all work needs to access; with 16 or more clients competing for this row, the work is essentially serialized on it.

The payment transaction with the recomputing trigger does not show the same increase in throughput; throughput rises marginally, then declines marginally.
The bottleneck in the recomputing version is not only in the warehouse row but also in the district rows. 
Since the recomputing trigger requires a read lock on all district rows to compute the new warehouse W\_YTD, the work is serialized by the warehouse lock and the district locks. 
Furthermore, because the recomputation of the YTD from the district rows and the update to the warehouse row occur in the same transaction, the district rows are locked until the warehouse operation completes.

\autoref{fig:hold-wh1} shows the change in the lock hold time of the warehouse row as the number of clients increases.
The transaction with the recomputing trigger has two further operations on customer rows that occur after the warehouse lock. 
As contention in the system increases, the probability of conflicts on these customer rows also increases, further increasing the warehouse lock hold time. 
The result is reduced throughput. 
In both cases, the chopped versions outperform the unchopped variants from 2 clients per warehouse onward, suggesting that at low contention, the benefit of transaction chopping is outweighed by the added overhead it introduces (e.g., individual commits).

\autoref{fig:gain-warehouses} shows the opposite story; we start with very high contention (32 clients trying to access the same warehouse row) and increase the number of warehouses to 8.
In all cases, reducing the contention increases the throughput. 
However, this effect is most pronounced for the chopping with an incremental trigger, which rises the fastest.
At 8 warehouses and 32 clients (effectively 4 clients per warehouse), throughput exceeds 10,000 payments per second for the chopped version of the transaction with the incremental trigger.
This significant increase can be explained by the removal of the main bottleneck, namely the warehouse row, causing the throughput to grow almost linearly with the number of warehouse rows. 
\autoref{fig:hold-c32} shows this effect; the time the warehouse lock is held per transaction decreases when increasing the number of warehouses.
The other cases show a smaller increase in throughput; \autoref{fig:hold-c32} explains why: adding more warehouse rows does not strongly affect the median time a transaction holds a lock on such a row.

\subsection{Contention Breakdown}
\label{sec:contention-breakdown}
\begin{figure}[t]
  \centering
  \includegraphics[width=\columnwidth]{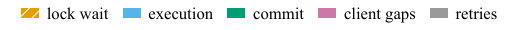}\\[2pt]
  \begin{subfigure}[t]{0.48\columnwidth}
    \includegraphics[width=\linewidth]{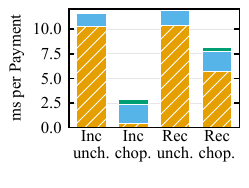}
    \caption{1 warehouse, 8 clients}
    \label{fig:decomp-wh1-c8}
  \end{subfigure}
  \hfill
  \begin{subfigure}[t]{0.48\columnwidth}
    \includegraphics[width=\linewidth]{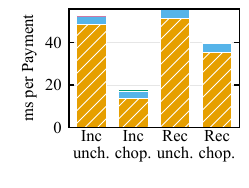}
    \caption{1 warehouse, 32 clients}
    \label{fig:decomp-wh1-c32}
  \end{subfigure}
  \\[4pt]
  \begin{subfigure}[t]{0.48\columnwidth}
    \includegraphics[width=\linewidth]{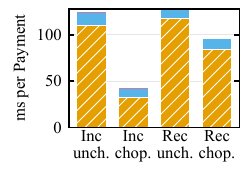}
    \caption{1 warehouse, 64 clients}
    \label{fig:decomp-wh1-c64}
  \end{subfigure}
  \hfill
  \begin{subfigure}[t]{0.48\columnwidth}
    \includegraphics[width=\linewidth]{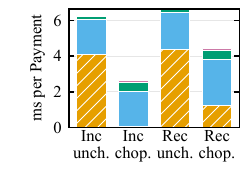}
    \caption{8 warehouses, 32 clients}
    \label{fig:decomp-wh8-c32}
  \end{subfigure}
  \caption{Where a Payment's time goes (mean per Payment).}
  \label{fig:decomp}
\end{figure}

To further analyze throughput changes across variants, we provide a breakdown of transaction time spent in various parts of the system. These measurements are grouped into four categories:

\begin{enumerate}
\item \textbf{Lock wait}: time per Payment blocked on any database lock (warehouse, district, customer).
\item \textbf{Execution}: time inside statement calls, from send to result, minus lock wait.
\item \textbf{Commit}: time of the commit call, from send to acknowledgment, including the round trip, log flush, and lock release.
\item \textbf{Client gaps}: client-side time between receiving a response and sending the next request.
\end{enumerate}

\autoref{fig:decomp-wh1-c8} shows where a Payment’s time goes for 8 clients and a single warehouse.
With the incremental trigger, chopping reduces the lock wait from about 10 ms to nearly zero, confirming empirically that smaller pieces hold locks for shorter and thus shorten lock waits.
With the recomputing trigger, the reduction is smaller, likely because the trigger is merged into a piece of four operations that holds the warehouse lock longer, so other transactions wait longer for it.
Execution time increases slightly; the total work remains the same, but there are more round trips between pieces.
Committing pieces independently adds only a small commit overhead.

Next, we increase the number of clients per warehouse to 32.
This configuration forces all 32 clients to serialize their triggers over a single warehouse row.
Therefore, we expect longer lock wait times.
\autoref{fig:decomp-wh1-c32} shows that the lock wait per payment increases more than 4-fold for the unchopped incremental version. 
Similarly, the lock wait time for the chopped incremental version went from almost zero to over 15 ms per Payment, whereas the execution time remained the same.
This is because every client must be serialized across the warehouse row, which creates a lower bound on lock wait time.
For the recomputing variant, we see the same pattern, although the lock wait reduction is not as stark for its chopped variant; this is still because the operation that accesses the warehouse row is in a larger piece.
Due to the long lock wait times, the commit time is negligible.

When we further increase contention in the system by having 64 clients per warehouse, we see the same patterns.
\autoref{fig:decomp-wh1-c64} shows that chopping reduces the lock wait time per transaction up to a lower bound. 
The incremental trigger has lower lock wait times because the warehouse operation is in a smaller piece.

Finally, we increase the number of warehouses to 8 with 32 clients, i.e., 4 clients per warehouse.
\autoref{fig:decomp-wh8-c32} shows the lowest lock wait among all configurations, as it has the fewest clients per warehouse.
The chopped variant with the incremental trigger shows no lock wait at all, so the warehouse lock is no longer the bottleneck.
The chopped variant with the recomputing trigger still waits for locks, likely because the trigger is merged into a larger piece.
This is also the only configuration where the commit overhead is clearly visible, since the other costs are small.
Because we run the database in RAM, commits are cheap; on storage that requires log flushes, committing many individual pieces could become a bottleneck.

\subsection{Latency}

\begin{figure}[t]
  \centering
  \includegraphics[width=\columnwidth]{\figdir/legend_arms}\\[2pt]
  \begin{subfigure}[t]{0.48\columnwidth}
    \includegraphics[width=\linewidth]{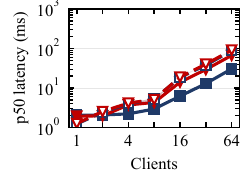}
    \caption{1 warehouse}
    \label{fig:latency50-wh1}
  \end{subfigure}
  \hfill
    \begin{subfigure}[t]{0.48\columnwidth}
    \includegraphics[width=\linewidth]{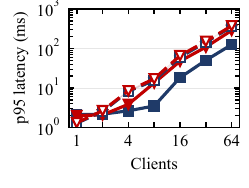}
    \caption{1 warehouse}
    \label{fig:latency-wh1}
  \end{subfigure}
  \caption{Median (p50) and p95 latency of a Payment.}
  \label{fig:latency}
\end{figure}

In the previous experiments, we investigated the impact of transaction chopping with triggers on throughput and on the time breakdown of the average transaction as contention increased.
In this experiment, we will examine how transaction chopping with triggers affects the transaction's p50 and p95 latency, rather than the mean latency.
The p50 latency indicates how long a typical transaction takes to execute, whereas the p95 latency indicates how poorly the 5\% slowest transactions perform.
We characterize the bounds of these effects, i.e., the configurations under which transaction chopping has no impact on transaction latency, as opposed to those where it does.

\autoref{fig:latency50-wh1} shows the impact on p50 latency as the number of clients increases, with a single warehouse.
Increasing the number of clients from 1 to 8 has little impact on p50 latency across all variants.
However, from 16 clients and upwards, the p50 latency increases roughly linearly with the number of clients, indicating a phase change.
This matches the results from \autoref{sec:contention} and \autoref{sec:contention-breakdown}.
The maximum throughput is at 8 clients; after that, it degrades because warehouse row accesses must be serialized.

However, this only shows the impact of increasing consistency on the typical transaction.
\autoref{fig:latency-wh1} shows the impact of increasing the number of clients on the latency of the slowest transactions.
In this figure, we see that p95 increases approximately linearly with the number of clients across all variants except one: the chopped incremental variant.
This variant shows a clear benefit of chopping that was not visible in the median transaction.
The p95 of the chopped incremental variant is approximately equal to its p50. 
In other words, 95\% of transactions take the same time to execute as a typical Payment transaction.

\subsection{Best-performing Chopping Size}
\begin{figure}[t]
  \centering
  \includegraphics[width=\columnwidth]{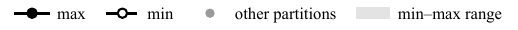}\\[2pt]
  \begin{subfigure}[t]{0.48\columnwidth}
    \includegraphics[width=\linewidth]{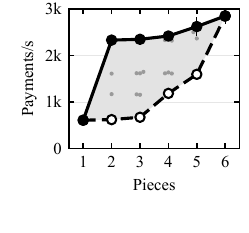}
    \caption{8 clients}
    \label{fig:e3-minmax-pieces-8c}
  \end{subfigure}
  \hfill
  \begin{subfigure}[t]{0.48\columnwidth}
    \includegraphics[width=\linewidth]{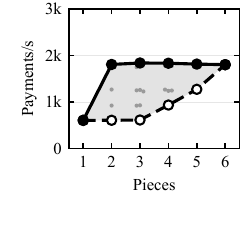}
    \caption{32 clients}
    \label{fig:e3-minmax-pieces-32c}
  \end{subfigure}

    \begin{subfigure}[t]{0.48\columnwidth}
    \includegraphics[width=\linewidth]{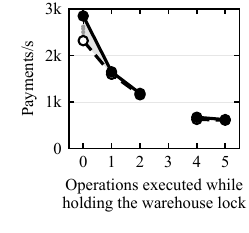}
    \caption{8 clients}
    \label{fig:e3-minmax-ops-8c}
  \end{subfigure}
  \hfill
  \begin{subfigure}[t]{0.48\columnwidth}
    \includegraphics[width=\linewidth]{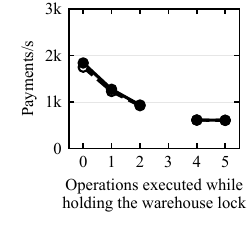}
    \caption{32 clients}
    \label{fig:e3-minmax-ops-32c}
  \end{subfigure}
    \caption{Throughput of every contiguous partition of the finest chopping of the transaction with an incremental trigger}
  \label{fig:e3-minmax-split}
  
\end{figure}

In the previous three experiments, we performed transaction chopping and used the finest chopping to analyze its benefits.
However, the goal of transaction chopping is increased performance rather than achieving the finest correct chopping.
The finest chopping does not necessarily yield the best chopping performance, as the commit overhead of having more pieces may degrade performance.
To this end, we measure the performance of every correct merging of the finest chopping, up to and including a single unchopped transaction. 
Additionally, we study whether the order in which pieces are merged affects performance, rather than only the number of pieces that are merged.

\autoref{fig:e3-minmax-pieces-8c} shows the throughput of every correct chopping of the transaction with the incremental trigger.
Filled black circles mark the best throughput for a given piece count, open circles the worst, and grey dots the partitions in between.
Here, finer choppings perform better.
However, many grey dots lie on horizontal lines across the piece counts: once a partition contains its most harmful merge, that merge bounds the throughput, and subsequent merges cannot improve it.

\autoref{fig:e3-minmax-pieces-32c} shows the impact of increasing the number of clients per warehouse to 32.
From 2 to 6 pieces, the best throughput remains the same, indicating a bottleneck already reached at 2 pieces.
As shown by previous experiments, at 32 clients per warehouse, this is likely the warehouse row.
To check this, \autoref{fig:e3-minmax-split} shows the same throughput results, but with the number of operations executed while the warehouse lock is held on the x-axis instead of the number of pieces (i.e., the number of operations that execute after the warehouse operation in its piece).
\autoref{fig:e3-minmax-ops-8c} and \autoref{fig:e3-minmax-ops-32c} show a clear pattern with almost no variance: the number of operations executed while holding the warehouse lock directly determines the throughput.
Since the warehouse row is the contended row in our experiment, we conclude: when a single lock is the bottleneck, the best chopping keeps as few operations as possible after the operation that acquires this lock within its piece.

\section{Related Work}
\paragraph{Transaction Chains}
Transaction chains access data distributed across multiple servers~\cite{zhang2013transaction}. 
A transaction chain represents a transaction as a sequence of hops, with each hop executed deterministically at one server, and servers may be repeated.
Zhang et al. use transaction chopping to split distributed transactions, so that each piece can be executed at a hop.
They differentiate between user and system chains, where system chains maintain derived tables that are constructed from base tables.
In other words, system chains are a variant of transaction triggers.
According to Zhang et al., system chains are technically part of the user chain in the SC-graph and must be accounted for during chopping.
However, the system chains of a transaction chain are assumed either to commute or to start at the same base table row. 
Therefore, they are not considered during transaction chopping.
Our work, by contrast, allows arbitrary triggers which need not commute.

ImmortalChopper~\cite{fang2026immortalchopper} extends transaction chains to support one-node response in edge nodes with lazy replication. 
It ensures serializable execution even if an edge node fails before the lazy replication of the first hop reaches the backup.
To this end, they introduce ChopperGraph, which introduces a new directed dependency edge that enables reasoning about whether hops can be re-executed after a stale read.

\paragraph{Brook-2PL}
Brook-2PL~\cite{habibi2025brook} uses \textit{partial} transaction chopping to increase concurrency. Their partial transaction chopping allows locks to be held across subtransaction boundaries.

\paragraph{Modular Concurrency Control}
Xie et al.~\cite{xie2015high} adapt transaction chopping rules to allow for finer choppings and therefore more concurrency.

\paragraph{Scaling Multicore Databases via Constrained Parallel Execution}
IC3~\cite{wang2016scaling} uses transaction chopping as a static analysis, yet allows certain SC-cycles to persist into execution. 
Essentially, IC3 uses an adapted concurrency control protocol to accommodate choppings with SC-cycles. 

None of the above approaches, however, consider triggers.

\section{Conclusion}
In this paper, we presented \textsc{Trigger-Aware-Finechop}, an extension of classic transaction chopping that enables transaction chopping whose execution is serializable in the presence of triggers.
The experiments demonstrated that this chopping yields performance gains when the finest chopping minimizes the lock-hold time of highly contended data.

\section{AI-GENERATED CONTENT ACKNOWLEDGMENT}
This article includes limited use of AI tools. 
Claude was used for minor language editing, such as grammar checking, and the generation of an initial draft of the TikZ figures.
Furthermore, Claude code assisted with writing the code and running the experiments.
All conceptual, experimental, and analytical contributions are solely those of the authors.

\bibliographystyle{ACM-Reference-Format}
\bibliography{references}

\end{document}